\documentclass[11pt]{article}
\usepackage{indentfirst}
\usepackage{float}

\usepackage{tikz}
\usetikzlibrary{positioning, arrows.meta, patterns}

\usepackage[utf8]{inputenc}
\usepackage{amsmath}
\usepackage{amssymb}
\usepackage{amsthm}
\usepackage{cite}
\usepackage{braket}
\usepackage{booktabs}
\usepackage{xcolor}
\usepackage{enumitem}
\usepackage[colorlinks=true,linkcolor=black,citecolor=black,urlcolor=blue!60!black]{hyperref}

\newtheorem{theorem}{Theorem}
\newtheorem{corollary}{Corollary}
\newtheorem{definition}{Definition}
\newtheorem{lemma}{Lemma}
\newtheorem{example}{Example}

\newtheorem{remark}{Remark}

\newcommand\blfootnote[1]{%
  \begingroup
  \renewcommand\thefootnote{}\footnote{#1}%
  \addtocounter{footnote}{-1}%
  \endgroup
}

\newcommand{\F}{\mathbb{F}}
\newcommand{\R}{\mathbb{R}}
\newcommand{\T}{\mathbf{T}}
\newcommand{\Sm}{\mathbf{M}}
\newcommand{\A}{\mathbf{A}}
\newcommand{\Bm}{\mathbf{B}}
\newcommand{\Q}{\mathbf{Q}}
\newcommand{\I}{\mathbf{I}}
\newcommand{\cU}{\mathcal{U}}
\newcommand{\cK}{\mathcal{K}}
\newcommand{\cP}{\mathcal{P}}
\newcommand{\cX}{\mathcal{X}}
\newcommand{\cY}{\mathcal{Y}}

\newcommand{\cZ}{\mathcal{Z}}
\newcommand{\cE}{\mathcal{E}}
\newcommand{\cH}{\mathcal{H}}
\newcommand{\cG}{\mathcal{G}}
\newcommand{\cA}{\mathcal{A}}
\newcommand{\cC}{\mathcal{C}}
\newcommand{\cR}{\mathcal{R}}

\newcommand{\cS}{\mathcal{S}}

\newcommand{\cJ}{\mathcal{J}}
\newcommand{\bx}{\boldsymbol{x}}
\newcommand{\br}{\boldsymbol{r}}
\newcommand{\nul}{\operatorname{nullspace}}
\newcommand{\cone}{\operatorname{cone}}
\newcommand{\dd}{\operatorname{dist}}
\DeclareMathOperator{\rank}{rank}

\title{Linear Rank Cones Are Not Polyhedral}
\author{Hua Sun}
\date{}

\begin{document}
\maketitle

\blfootnote{
Hua Sun (email: hua.sun@unt.edu) is with the Department of Electrical Engineering at the University of North Texas.}

\begin{abstract}
For every $N\ge20$, no finite list of linear rank inequalities implies all the others. This holds over every nonempty collection of fields, in particular over every fixed field. Equivalently, the linear rank cone, the closure of the conic hull of the rank vectors of $N$ subspaces, is not polyhedral. We prove the stronger result that this cone is not semialgebraic: no finite list of polynomial inequalities describes it either. As a byproduct, the conic hull itself is not closed.
\end{abstract}

\allowdisplaybreaks
\emergencystretch=3em
\section{Introduction}\label{sec:intro}

The entropy region of $N$ random variables, the set of vectors of joint entropies of all subsets, has a closure that is a convex cone. Mat\'u\v{s} showed that this cone is not polyhedral for $N\ge4$: no finite list of linear information inequalities describes it~\cite{Matus_infinitely}. For the linear counterpart the question has remained open. For subspaces $\cU_1,\ldots,\cU_N$ of a finite-dimensional vector space, the rank vector lists $\dim\sum_{n\in\cA}\cU_n$ for every $\cA\subseteq[N]=\{1,\ldots,N\}$; over a finite field it is, up to a factor, the entropy vector of linearly related random variables. A linear inequality that holds for all rank vectors is a linear rank inequality. The closure of the conic hull of the rank vectors is the linear rank cone. It is polyhedral for $N\le5$: for $N\le3$ the Shannon inequalities~\cite{Yeung_book} suffice~\cite{HRSV}, for $N=4$ the Shannon inequalities and the Ingleton inequality~\cite{Ingleton} suffice~\cite{HRSV}, and for $N=5$ Dougherty, Freiling and Zeger found the complete list, with $24$ new inequalities~\cite{DFZ_five}. They allow subspaces over any field, and asked whether for each fixed $N$ finitely many linear rank inequalities imply all the others~\cite{DFZ_five}. K\"uhne and Yashfe asked the same question over one fixed field, in the form of whether the linear rank cone over that field is polyhedral~\cite{KY_undecidable}. We show that both answers are negative for every $N\ge20$: over every fixed field, which answers the question of K\"uhne and Yashfe, and over all fields together, which answers the question of Dougherty, Freiling and Zeger. Both are cases of one statement, over an arbitrary nonempty collection of fields.

\subsection{Idea of the proof}\label{sec:idea}

The proof rests on a simple fact about finitely generated cones. Suppose $S$ and $V$ are linear functions that are nonnegative on such a cone, and $V=0$ forces $S=0$. Then $S\le cV$ on the whole cone, with $c$ the largest ratio $S/V$ among the finitely many generators with $V>0$, or $c=0$ if there are none. To show that a cone is not finitely generated, it therefore suffices to find such $S$ and $V$ together with points where $V=1$ and $S$ is as large as we like.

We find $S$ and $V$ in a problem about matrices. Take two invertible matrices, a translation and a multiplier, and two subspaces of the space they act on, a seed and a parity subspace. Let $S$ be the dimension of the seed, and let the violation $V$ count, in dimensions, how far the matrices and subspaces are from satisfying five conditions. A dimension bound shows that $V=0$ forces $S=0$, and it bounds $S$ in terms of $V$ and the ambient dimension. On the other hand, permutations of a cycle give examples with $V=1$, while $S$ grows without bound as the cycle gets longer.

It remains to make $S$ and $V$ linear functions of rank vectors. A matrix $\A$ can be recorded by the subspace of pairs $(\bx,\A\bx)$, so the matrices and subspaces can be encoded by an arrangement of a fixed number of subspaces, on whose rank vector $S$ and $V$ are linear functions. The key step is to show that the dimension bound holds not only on such encodings but, up to a correction term that vanishes on encodings, at every point of the linear rank cone, over every collection of fields. The implication $V=0\Rightarrow S=0$ then holds on a face of the cone that contains the cycle examples, and this face cannot be finitely generated. Section~\ref{sec:preview} previews these steps, Sections~\ref{sec:matrix}--\ref{sec:proofs} give the details, and Appendix~\ref{app:deps} lists how the results depend on each other.

\subsection{Two further results}\label{sec:beyond}

The main result is Theorem~\ref{thm:main}: for $N\ge20$ no finite list of linear rank inequalities suffices. We prove two further results, each over every nonempty collection of fields.

\emph{No finite polynomial description.} For $N\ge20$ the linear rank cone is not semialgebraic: no finite list of polynomial inequalities describes it (Corollary~\ref{cor:semialg}). Since linear inequalities are polynomial, this implies Theorem~\ref{thm:main}. It follows from a sharp estimate on a normalized slice of the cone: there, at violation at most a small $\varepsilon$, the largest seed dimension behaves like $\varepsilon\log_2(1/\varepsilon)$ (Corollary~\ref{cor:boundary}). The logarithmic factor rules out a semialgebraic description of the cone.

\emph{The conic hull is not closed.} For $N\ge20$ the encodings of the cycles used for Theorem~\ref{thm:main} give a point of the linear rank cone that is not a conic combination of rank vectors, for every nonempty collection of fields (Corollary~\ref{prop:nonattained}).

\section{Problem Statement}\label{sec:problem}

Fix a field $\F$ and a number $N$ of subspaces. An \emph{arrangement} consists of subspaces $\cU_1,\ldots,\cU_N$ of a common finite-dimensional space over $\F$. Its \emph{rank vector} $\br\in\R^{2^N-1}$ is
\begin{align*}
r(\cA)=\dim\sum_{n\in\cA}\cU_n,\qquad \emptyset\ne\cA\subseteq[N],
\end{align*}
and we set $r(\emptyset)=0$; the numbers $r(\cA)$ are its \emph{rank coordinates}. Let $\cR_N(\F)$ be the set of rank vectors, $\cone(\cdot)$ the conic hull, the set of \emph{conic combinations} (finite linear combinations with nonnegative coefficients), and an overline the closure. The \emph{linear rank cone} over $\F$ and, for a nonempty collection $\Phi$ of fields, the linear rank cone over $\Phi$ are
\begin{align*}
\cC_N(\F)=\overline{\cone(\cR_N(\F))},\qquad \cC_N(\Phi)=\overline{\cone\Big(\bigcup_{\F\in\Phi}\cR_N(\F)\Big)}.
\end{align*}
Thus $\cC_N(\F)=\cC_N(\{\F\})$, and all results are stated for a collection $\Phi$; the case of one field is $\Phi=\{\F\}$.
A linear rank cone is closed by definition; the conic hull itself need not be (Corollary~\ref{prop:nonattained}). Over a fixed field, direct sums add rank vectors, so every conic combination of rank vectors with rational coefficients is a positive rescaling of the rank vector of a direct sum. Across fields, $\cC_N(\Phi)$ contains by definition every conic combination of rank vectors over different fields;\footnote{In linear network coding, such combinations arise from time sharing between linear codes over different fields: using a code over $\F_q$ in some blocks and a code over $\F_{q'}$ in the others gives an entropy vector that is a conic combination of their rank vectors, with coefficients proportional to the number of blocks of each code times $\log q$ and $\log q'$, respectively.} such a combination need not be proportional to the rank vector of a single arrangement over any one field. A cone is \emph{polyhedral} if finitely many linear inequalities describe it, equivalently, if it is finitely generated, by the Minkowski--Weyl theorem~\cite[Theorem~1.3]{Ziegler}. If a linear function is nonnegative on a closed convex cone, the set of points of the cone where it vanishes is a \emph{face} of the cone~\cite{Ziegler}; it is itself a closed convex cone. A face of a polyhedral cone is polyhedral, since adding the inequality that the function is at most $0$ to a finite description of the cone gives a finite description of the face. We write a linear function of the rank vector as $f=\sum_{\cA}f_{\cA}\,r(\cA)$, with real coefficients $f_{\cA}$. A \emph{linear rank inequality} $f\ge0$ is one that holds for all rank vectors of $N$ subspaces over the fields considered, equivalently on $\cC_N(\Phi)$.

\section{Main Results}\label{sec:results}

\begin{theorem}\label{thm:main}
For every $N\ge 20$ and every nonempty collection $\Phi$ of fields, $\cC_N(\Phi)$ is not polyhedral. In particular, $\cC_N(\F)$ is not polyhedral for every field $\F$, finite or infinite.
\end{theorem}

Theorem~\ref{thm:main} is proved in Section~\ref{sec:proof-main}. The proof rests on an infinite family of linear rank inequalities on $20$ subspaces, Theorem~\ref{prop:valid} in Section~\ref{sec:core}. For $N\ge20$ the cones are also not semialgebraic: no finite list of polynomial inequalities describes them either (Corollary~\ref{cor:semialg} in Section~\ref{sec:proof-cor}).

\section{Proof Preview}\label{sec:preview}

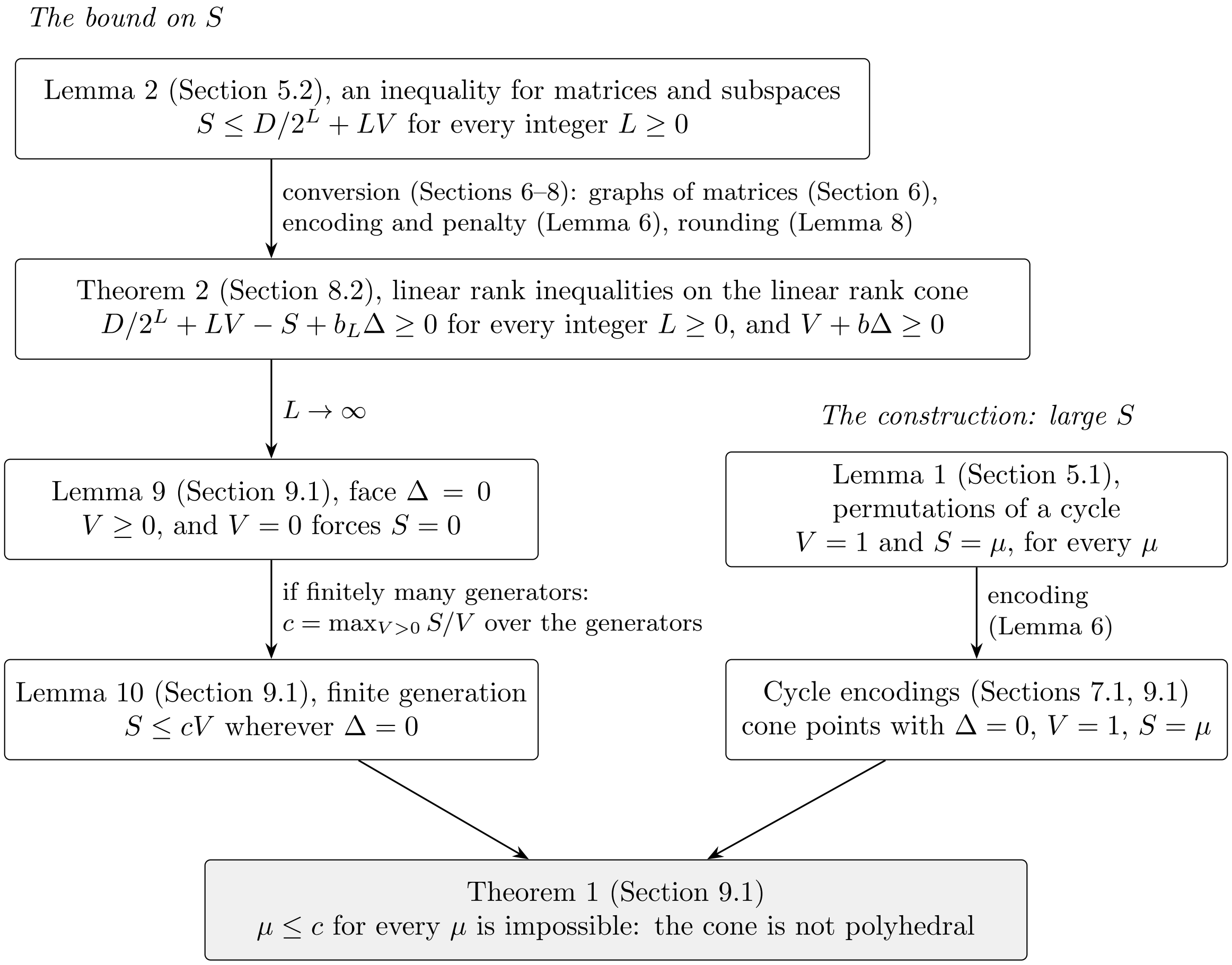
\begin{figure}[t]
\centering
\begin{tikzpicture}[font=\small,
  box/.style={draw, rounded corners=2pt, align=center, text width=6.4cm, minimum height=1.25cm},
  res/.style={box, fill=black!6},
  arr/.style={-{Stealth[length=2mm]}, semithick},
  lab/.style={font=\footnotesize, align=left}]
\node[font=\small\itshape, anchor=west] at (-3.2,1.15) {The bound on $S$};
\node[font=\small\itshape] at (8.8,-3.85) {The construction: large $S$};
\node[box, text width=10.4cm, anchor=west] (L1) at (-3.2,0) {\mbox{Lemma~\ref{lem:chain} (Section~\ref{sec:chain}), an inequality for matrices and subspaces}\\ \mbox{$S\le D/2^L+LV$ for every integer $L\ge0$}};
\node[box, text width=12.4cm, anchor=west] (L2) at (-3.2,-2.5) {\mbox{Theorem~\ref{prop:valid} (Section~\ref{sec:core}), linear rank inequalities on the linear rank cone}\\ \mbox{$D/2^L+LV-S+b_L\Delta\ge0$ for every integer $L\ge0$, and $V+b\Delta\ge0$}};
\node[box] (L3) at (0,-5.0) {Lemma~\ref{lem:zero} (Section~\ref{sec:proof-main}), face $\Delta=0$\\ \mbox{$V\ge0$, and $V=0$ forces $S=0$}};
\node[box] (L4) at (0,-7.5) {Lemma~\ref{lem:ratio} (Section~\ref{sec:proof-main}), finite generation\\ \mbox{$S\le cV$ wherever $\Delta=0$}};
\node[box, text width=6.0cm] (R1) at (8.8,-5.0) {Lemma~\ref{lem:witness} (Section~\ref{sec:witness}), permutations of a cycle\\ \mbox{$V=1$ and $S=\mu$, for every $\mu$}};
\node[box, text width=6.0cm] (R4) at (8.8,-7.5) {Cycle encodings (Sections~\ref{sec:identities}, \ref{sec:proof-main})\\ \mbox{cone points with $\Delta=0$, $V=1$, $S=\mu$}};
\node[res, text width=10cm] (T) at (4.3,-10.0) {Theorem~\ref{thm:main} (Section~\ref{sec:proof-main})\\ \mbox{$\mu\le c$ for every $\mu$ is impossible: the cone is not polyhedral}};
\draw[arr] (L3 |- L1.south) -- node[lab, right] {conversion (Sections~\ref{sec:graphs}--\ref{sec:closed}): graphs of matrices (Section~\ref{sec:graphs}),\\ encoding and penalty (Lemma~\ref{lem:encoding}), rounding (Lemma~\ref{lem:repair})} (L3 |- L2.north);
\draw[arr] (L3 |- L2.south) -- node[lab, right] {$L\to\infty$} (L3);
\draw[arr] (L3) -- node[lab, right] {if finitely many generators:\\ $c=\max_{V>0}S/V$ over the generators} (L4);
\draw[arr] (R1) -- node[lab, right] {encoding\\ (Lemma~\ref{lem:encoding})} (R4);
\draw[arr] (L4) -- (T); \draw[arr] (R4) -- (T);
\end{tikzpicture}
\caption{The two parts of the contradiction that proves Theorem~\ref{thm:main}. The bound is not a contradiction by itself, since the permutations of a cycle satisfy Lemma~\ref{lem:chain}; the contradiction arises only after finite generation turns ``$\Delta=V=0$ forces $S=0$'' into the proportional bound $S\le cV$.}
\label{fig:structure}
\end{figure}

The proof of Theorem~\ref{thm:main} sets two parts against each other, shown in Figure~\ref{fig:structure}: \emph{the bound}, on a dimension $S$ in terms of a violation $V$, and \emph{the construction}, in which $V$ stays bounded while $S$ grows. The roles resemble a converse and an achievability result. The bound carries the main work, in two steps: an inequality for matrices and subspaces (Section~\ref{sec:chain}), and its conversion into linear rank inequalities (Sections~\ref{sec:graphs}--\ref{sec:closed}). The construction is simple (Section~\ref{sec:witness}). The two parts meet in Section~\ref{sec:proofs}.

\emph{Configurations (Section~\ref{sec:matrix}).} Section~\ref{sec:matrix} collects every statement about one class of matrices and subspaces, which involves no rank vectors. A configuration consists of two invertible $D\times D$ matrices, a translation $\T$ and a multiplier $\Sm$, and two subspaces of $\F^D$, a seed subspace $\cS$ of dimension $S$ and a parity subspace $\cP$ of dimension $P$. Five conditions on these objects, in three groups (copy, even part in $\cP$, separation), let the span of $\cS,\T\cS,\T^2\cS,\ldots$ double again and again, which is impossible in $\F^D$ unless $S=0$. The violation $V$ counts, in dimensions, how far the five conditions fail, and $V=0$ exactly when all five hold. The three results on configurations are the cycle configurations (Lemma~\ref{lem:witness}), the chain inequalities (Lemma~\ref{lem:chain}) and the parity bound (Lemma~\ref{lem:parity}).

\emph{The bound, step 1: an inequality for configurations (Section~\ref{sec:chain}).} Lemma~\ref{lem:chain} shows that small violation still bounds $S$: every configuration satisfies $S\le D/2^L+LV$ for every integer $L\ge0$. In particular, $V=0$ forces $S=0$.

\emph{The bound, step 2: conversion into linear rank inequalities (Sections~\ref{sec:graphs}--\ref{sec:closed}).} Lemma~\ref{lem:chain} is an inequality for matrices and subspaces, while a rank vector records only dimensions of sums of subspaces. A single matrix $\A$ is recorded by a subspace, its graph, the set of pairs $(\bx,\A\bx)$ (Section~\ref{sec:graphs}). The design work is to record the whole configuration at once and consistently, so that the violation, which compares products of the matrices and images of the subspaces, can be computed from dimensions. Section~\ref{sec:circuit} does this with $20$ subspaces, called the encoding of the configuration, on which $D$, $S$, $P$ and $V$ are fixed linear functions of the rank vector. It also defines a penalty $\Delta$, another linear function, which is nonnegative at the rank vector of every arrangement of $20$ subspaces and is $0$ there exactly when the arrangement is an encoding (Lemma~\ref{lem:encoding}). On encodings, Lemma~\ref{lem:chain} applies directly; this gives an inequality valid at every rank vector with $\Delta=0$. The key step is to remove this restriction by rounding: Section~\ref{sec:closed} changes every arrangement of $20$ subspaces into an encoding while changing each rank coordinate by at most an absolute constant times $\Delta$, for every field and dimension (Lemma~\ref{lem:repair}). The conversion thus has three ingredients: the encoding, the penalty and the rounding. Together they show that, up to a multiple of $\Delta$, the bound holds on every rank vector, and by continuity on the linear rank cone (Theorem~\ref{prop:valid}):
\begin{align}
D/2^L+LV-S+b_L\Delta\ge0\quad\mbox{for every integer } L\ge0,\qquad V+b\Delta\ge0, \label{eq:valid}
\end{align}
with constants $b_L$ and $b$ that do not depend on the collection $\Phi$ of fields. Each inequality in \eqref{eq:valid} is linear in the rank vector, so it is a linear rank inequality. The restriction can be removed at the cost of only $b_L\Delta$ because $\Delta$ checks only that an arrangement is the encoding of some configuration, which places no constraint on the matrices and subspaces, while the five conditions are never required: they are only measured by $V$, and Lemma~\ref{lem:chain} tolerates their failure (Remark~\ref{rem:cheap}).

\emph{The construction: large $S$ (Section~\ref{sec:witness}).} Lemma~\ref{lem:witness} constructs the cycle configurations, permutations of a cycle with $V=1$ and $S=\mu$ for every $\mu$. Their encodings (Lemma~\ref{lem:encoding}) are points of the cone with $\Delta=0$, $V=1$ and $S=\mu$.

\emph{The contradiction (Section~\ref{sec:proof-main}).} The inequality \eqref{eq:valid} is not yet a contradiction; the cycle encodings satisfy it. It enters through its consequences on the face $\Delta=0$ of the linear rank cone, which contains all encodings: there $V\ge0$, and letting $L\to\infty$ shows that $V=0$ forces $S=0$ (Lemma~\ref{lem:zero}). Suppose now that the cone had finitely many generators. Then so would the face, as a face of a polyhedral cone (Section~\ref{sec:problem}). A generator of the face with $V=0$ has $S=0$, and every other generator has a finite ratio $S/V$. With $c$ the largest of these finitely many ratios, $S\le cV$ at every generator, hence at every point of the face, since $S$ and $V$ are linear. This generator-ratio argument is Lemma~\ref{lem:ratio}. Infinitely many generators could have unbounded ratios, and the construction shows that they do: the points with $\Delta=0$, $V=1$ and $S=\mu$ contradict $S\le cV$ once $\mu>c$.

\emph{The corollaries (Sections~\ref{sec:nonattained} and~\ref{sec:proof-cor}).} Corollary~\ref{prop:nonattained} sets the same two parts against each other for $P$. At zero penalty and zero violation, every finite conic combination of rank vectors has $P=0$ (Lemma~\ref{lem:core}, from the exact statement $P=0$ at $V=0$ of Lemma~\ref{lem:parity}). The normalized cycle encodings have a limit with $D=1$, $\Delta=V=0$ and $P=1/2$. Corollary~\ref{cor:boundary} is the quantitative form of Theorem~\ref{thm:main}: the bound applies \eqref{eq:valid} with $2^L$ of order $1/\varepsilon$, and the construction uses the same cycle configurations. Its logarithmic boundary is not a power of $\varepsilon$, which shows that the cones are not semialgebraic (Corollary~\ref{cor:semialg}).

\section{Configurations: Dimension versus Violation}\label{sec:matrix}

Let $\T,\Sm$ be invertible $D\times D$ matrices over $\F$, called the \emph{translation} and the \emph{multiplier}, and let $\cS,\cP\subseteq\F^D$ be a \emph{seed subspace} and a \emph{parity subspace}, with $S=\dim\cS$ and $P=\dim\cP$. We call $(\F^D;\T,\Sm;\cS,\cP)$ a \emph{configuration}; we allow $D=0$, in which case all four objects are zero. For $i\ge0$, we call $\T^i\cS$, the image of $\cS$ under $\T^i$, the $i$-th \emph{translate} of $\cS$. We are interested in the following five conditions, in three groups:
\begin{align}
\underbrace{\Sm\T=\T^2\Sm,\quad \Sm\cS=\cS}_{\text{copy}},\qquad \underbrace{\cS\subseteq\cP,\quad \T^2\cP\subseteq\cP}_{\text{even part in }\cP},\qquad \underbrace{\cP\cap\T\cP=\{\boldsymbol 0\}}_{\text{separation}}. \label{eq:rel}
\end{align}
Together, these conditions make the span of the translates $\cS,\T\cS,\T^2\cS,\ldots$ double at each step. Call $\T^i\cS$ \emph{even} if $i$ is even and \emph{odd} if $i$ is odd.
\begin{itemize}[itemsep=1pt]
\item \emph{Copy} ($\Sm\T=\T^2\Sm$ and $\Sm\cS=\cS$). The first condition gives $\Sm\T^i=\T^{2i}\Sm$, so with the second, $\Sm\T^i\cS=\T^{2i}\Sm\cS=\T^{2i}\cS$. Hence $\Sm(\cS+\T\cS+\cdots+\T^{j-1}\cS)=\cS+\T^2\cS+\cdots+\T^{2j-2}\cS$: $\Sm$ takes the span of the first $j$ translates to the span of the first $j$ even translates, and since $\Sm$ is invertible, the two spans have the same dimension.
\item \emph{Even part in $\cP$} ($\cS\subseteq\cP$ and $\T^2\cP\subseteq\cP$). Applying $\T^2$ repeatedly keeps $\cP$ inside $\cP$, so $\T^{2i}\cS=(\T^2)^i\cS\subseteq(\T^2)^i\cP\subseteq\cP$: every even translate lies in $\cP$, and every odd translate $\T^{2i+1}\cS=\T(\T^{2i}\cS)$ lies in $\T\cP$.
\item \emph{Separation} ($\cP\cap\T\cP=\{\boldsymbol 0\}$). The span of the first $j$ even translates lies in $\cP$, and its image under $\T$, the span of the first $j$ odd translates, lies in $\T\cP$, so the two meet only in $\{\boldsymbol 0\}$. Both have the dimension of the span of the first $j$ translates: the even span by the copy step, and the odd span because $\T$ is invertible. Hence the first $2j$ translates span twice as many dimensions.
\end{itemize}
Thus $\cP$ distinguishes the even translates from the odd ones, which is why we call it the parity subspace. Together, the three groups form a \emph{doubling}: the first $2j$ translates span twice as many dimensions as the first $j$. Under \eqref{eq:rel} the doubling can be repeated without end, so starting from the $S$ dimensions of $\cS$, the first $2^L$ translates span $2^L S$ dimensions for every integer $L\ge0$. They all lie in $\F^D$, which has only $D$ dimensions. Hence a nonzero seed cannot satisfy \eqref{eq:rel}: the five conditions force $S=0$.

The \emph{violation} of a configuration measures, in dimensions, how far it fails \eqref{eq:rel}. It is the sum of five nonnegative terms, one per condition,
\begin{align}
V=\underbrace{v_{\times}+v_{\Sm}}_{\text{copy}}+\underbrace{v_{\cS}+v_{\cP}}_{\text{even part in }\cP}+\underbrace{v_{\cap}}_{\text{separation}}, \label{eq:V}
\end{align}
\begin{align*}
v_{\times}&=D-\dim\{\bx\in\F^D:\Sm\T\bx=\T^2\Sm\bx\}, & v_{\Sm}&=S-\dim\{\bx\in\cS:\Sm\bx\in\cS\},\\
v_{\cS}&=S-\dim\{\bx\in\cS:\bx\in\cP\}, & v_{\cP}&=P-\dim\{\bx\in\cP:\T^2\bx\in\cP\},\\
v_{\cap}&=\dim\{\bx\in\cP:\bx\in\T\cP\}.
\end{align*}
Each term counts the dimensions on which its condition fails, so it is $0$ exactly when the condition holds: the first four count the dimensions of $\F^D$, $\cS$, $\cS$ and $\cP$ outside the subspace where the condition holds, and the last counts the dimensions shared by $\cP$ and $\T\cP$. Equivalently, $v_{\times}=\rank(\Sm\T-\T^2\Sm)$ and $v_{\cS}=\dim\cS-\dim(\cS\cap\cP)$. Thus $V=0$ exactly when \eqref{eq:rel} holds, and then $S=0$.

\subsection{Cycle configurations}\label{sec:witness}

This subsection gives the construction of Figure~\ref{fig:structure}. The \emph{cycle configurations} are permutation configurations on a cycle of odd length, with a single violated condition, $V=1$, and arbitrarily large $S$; Example~\ref{ex:nine} shows the one of length nine. We number the positions so that $\T^2$ advances one place around the cycle.

\begin{example}[A cycle of length nine]\label{ex:nine}
Let $D=9$ with basis $\boldsymbol e_0,\ldots,\boldsymbol e_8$ of $\F^9$ and indices modulo $9$. The configuration $(\F^9;\T,\Sm;\cS,\cP)$ has translation $\T\boldsymbol e_j=\boldsymbol e_{j+5}$, multiplier $\Sm\boldsymbol e_j=\boldsymbol e_{2j}$, seed subspace $\cS=\mathrm{span}\{\boldsymbol e_3,\boldsymbol e_6\}$ and parity subspace $\cP=\mathrm{span}\{\boldsymbol e_3,\boldsymbol e_4,\boldsymbol e_5,\boldsymbol e_6\}$. Both $\T,\Sm$ are permutations, $\T^2\boldsymbol e_j=\boldsymbol e_{j+10}=\boldsymbol e_{j+1}$, and $\Sm\T\boldsymbol e_j=\boldsymbol e_{2j+10}=\boldsymbol e_{2j+1}=\T^2\Sm\boldsymbol e_j$. Three facts give the terms of \eqref{eq:V}.
\begin{itemize}[itemsep=1pt]
\item $\Sm$ exchanges the two seed positions: $3\mapsto6$ and $6\mapsto12=3$. So $\Sm\cS=\cS$ and $v_{\Sm}=0$.
\item $\T$ moves the parity interval $\{3,4,5,6\}$ to the disjoint interval $\{8,0,1,2\}$. So $\cP\cap\T\cP=\{\boldsymbol 0\}$ and $v_{\cap}=0$.
\item $\T^2$ moves exactly one position out of the parity interval: $3,4,5$ go to $4,5,6$, and $6$ goes to $7$. So $v_{\cP}=1$.
\end{itemize}
Also $v_{\times}=0$, and $v_{\cS}=0$ since the seed positions lie in the interval. Thus $(D,S,P,V)=(9,2,4,1)$ over every field.
\end{example}

\begin{figure}[H]
\centering
\begin{tikzpicture}[scale=1.15,
  cpos/.style={circle, draw, minimum size=6.5mm, inner sep=0pt, font=\small},
  par/.style={cpos, fill=black!12},
  seed/.style={par, double, double distance=1pt},
  img/.style={cpos, dashed},
  brk/.style={-{Stealth[length=2.2mm]}, very thick, red!75!black},
  mul/.style={{Stealth[length=2mm]}-{Stealth[length=2mm]}, thick, blue!60!black},
  tr/.style={-{Stealth[length=2mm]}, thick, black!60, dashed},
  ok/.style={-{Stealth[length=1.6mm]}, black!35}]
\foreach \i in {0,...,8} { \coordinate (p\i) at ({90-40*\i}:2.1); }
\foreach \i/\st in {0/img,1/img,2/img,3/seed,4/par,5/par,6/seed,7/cpos,8/img} { \node[\st] (n\i) at (p\i) {\i}; }
\foreach \i [evaluate=\i as \j using {int(mod(\i+1,9))}] in {0,1,2,3,4,5,7,8} { \draw[ok] (n\i) to[bend left=12] (n\j); }
\draw[brk] (n6) to[bend left=12] node[below left, font=\small, text=red!75!black] {$\T^2$} (n7);
\draw[mul] (n3) to[bend right=12] node[pos=0.5, above, font=\small, text=blue!60!black] {$\Sm$} (n6);
\draw[tr] (n3) to[bend left=10] node[pos=0.45, above, font=\small] {$\T$} (n8);
\end{tikzpicture}
\caption{The cycle configuration of Example~\ref{ex:nine}. Gray arrows show $\T^2$, which advances one place. Shaded positions span $\cP$, double circles span $\cS$, and dashed positions span $\T\cP$. The multiplier $\Sm$ exchanges the seed positions $3$ and $6$. The translation $\T$ advances five places and moves the parity interval $\{3,4,5,6\}$ to the disjoint interval $\{8,0,1,2\}$. Finally, $\T^2$ sends $6$ to $7$, outside the parity interval, which is the only failure ($v_{\cP}=1$, red).}
\label{fig:cycle}
\end{figure}
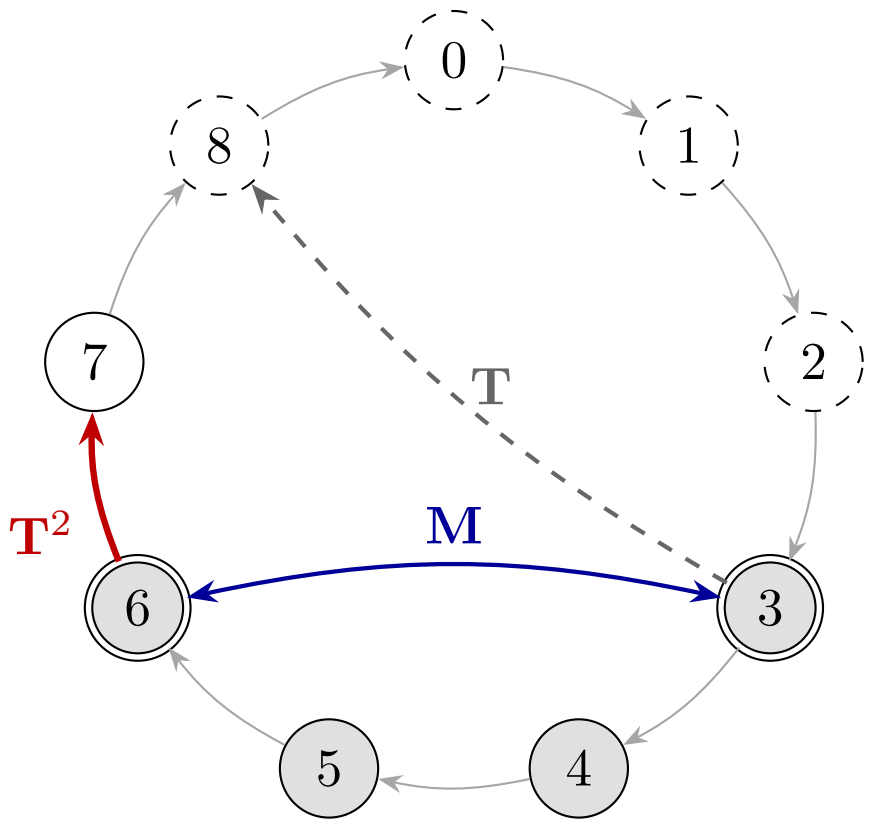

For a seed of dimension $\mu$, choose $D=3(2^\mu-1)$, so that doubling the positions $3,6,\ldots,3\cdot2^{\mu-1}$ modulo $D$ returns to $3$ after $\mu$ steps.

\begin{lemma}[Cycle configurations]\label{lem:witness}
For every integer $\mu\ge1$ and every field, there is a configuration with $(D,S,P,V)=(3(2^\mu-1),\,\mu,\,(D-1)/2,\,1)$.
\end{lemma}

\begin{proof}
Let $D=3(2^\mu-1)$, which is odd, with basis $\boldsymbol e_0,\ldots,\boldsymbol e_{D-1}$ of $\F^D$ and indices modulo $D$. The configuration $(\F^D;\T,\Sm;\cS,\cP)$ has
\begin{align*}
&\T\boldsymbol e_j=\boldsymbol e_{j+(D+1)/2},\qquad \Sm\boldsymbol e_j=\boldsymbol e_{2j},\\
&\cS=\mathrm{span}\{\boldsymbol e_3,\boldsymbol e_6,\ldots,\boldsymbol e_{3\cdot2^{\mu-1}}\},\qquad \cP=\mathrm{span}\{\boldsymbol e_j:\ 3\le j\le3\cdot2^{\mu-1}\}.
\end{align*}
$\T$ is a permutation matrix, and so is $\Sm$ since $D$ is odd, so both are invertible. The seed is spanned by the positions $3\cdot2^i$, $0\le i<\mu$, so $S=\mu$, and $\cP$ is spanned by an interval of $3\cdot2^{\mu-1}-2=(D-1)/2$ positions. The five terms of \eqref{eq:V} are as follows.
\begin{itemize}[itemsep=1pt]
\item $v_{\times}=0$: since $2(D+1)/2=D+1\equiv1$ modulo $D$, $\Sm\T\boldsymbol e_j=\boldsymbol e_{2j+1}=\T^2\Sm\boldsymbol e_j$.
\item $v_{\Sm}=0$: $\Sm$ sends the position $3\cdot2^i$ to $3\cdot2^{i+1}$, and $3\cdot2^\mu\equiv3$ modulo $D$, so $\Sm$ permutes the seed positions.
\item $v_{\cS}=0$: the seed positions lie in the interval.
\item $v_{\cP}=1$: $\T^2$ advances every position by $D+1\equiv1$, so it moves the interval by one place, and exactly one position leaves it.
\item $v_{\cap}=0$: $\T$ moves the interval by $(D+1)/2$, its length plus one, to the positions $3\cdot2^{\mu-1}+2,\ldots,D+2$, which are disjoint from it modulo $D$.
\end{itemize}
Hence $V=1$. All matrices have entries $0$ and $1$, so the computation holds over every field.
\end{proof}

\subsection{Chain inequalities}\label{sec:chain}

This subsection starts the bound of Figure~\ref{fig:structure}. When the conditions hold only up to violation $V$, each doubling loses some dimensions, and this subsection counts them. We name the two spans used in the doubling, the spans of the first $j$ translates and of the first $j$ even translates, two (block) Krylov subspaces~\cite[Chapter~6]{Saad}:
\begin{align*}
\cK_j=\cS+\T\cS+\cdots+\T^{j-1}\cS,\qquad \cK_j^{\mathrm e}=\cS+\T^2\cS+\cdots+\T^{2j-2}\cS.
\end{align*}
Splitting the first $2j$ translates into the $j$ even and the $j$ odd ones,
\begin{align}
\cK_{2j}=\sum_{i=0}^{2j-1}\T^i\cS=\sum_{i=0}^{j-1}\T^{2i}\cS+\sum_{i=0}^{j-1}\T^{2i+1}\cS=\cK_j^{\mathrm e}+\T\cK_j^{\mathrm e}. \label{eq:split2}
\end{align}
At zero violation, the copy condition gives $\dim\cK_j^{\mathrm e}=\dim\cK_j$, and the even-part and separation conditions make the sum in \eqref{eq:split2} direct, so $\dim\cK_{2j}=2\dim\cK_j$; Example~\ref{ex:double} checks this for $j=1,2$. With violation, $\dim\cK_{2j}$ can fall short of $2\dim\cK_j$, and the shortfall is counted after the example.

\begin{example}[Two doublings at zero violation]\label{ex:double}
Assume \eqref{eq:rel}, i.e., zero violation.

\emph{Copy.} Since $\T^2=\Sm\T\Sm^{-1}$ and $\Sm^{-1}\cS=\cS$ (the copy conditions), $\cK_2^{\mathrm e}=\cS+\T^2\cS=\Sm(\cS+\T\cS)=\Sm\cK_2$, so $\dim\cK_2^{\mathrm e}=\dim\cK_2$.

\emph{Even part and separation.} Since $\cS\subseteq\cP$ and $\T^2\cP\subseteq\cP$ (the even-part conditions), $\cK_2^{\mathrm e}\subseteq\cP$ and $\T\cK_2^{\mathrm e}\subseteq\T\cP$. Since $\cP\cap\T\cP=\{\boldsymbol 0\}$ (separation), the sum $\cK_4=\cK_2^{\mathrm e}+\T\cK_2^{\mathrm e}$ is direct, and $\dim\cK_4=2\dim\cK_2$.

\emph{Counting.} The same two steps with $j=1$, where $\cK_1^{\mathrm e}=\cK_1=\cS$, give $\dim\cK_2=2S$. Hence $D\ge\dim\cK_4=4S$.
\end{example}

With violation, each step of Example~\ref{ex:double} can fall short by some dimensions, counted by the terms of $V$ in its group. The proof of the next lemma follows the example, with its middle step split into even part and separation. By \eqref{eq:split2},
\begin{align*}
\dim\cK_{2j}=2\dim\cK_j^{\mathrm e}-\dim(\cK_j^{\mathrm e}\cap\T\cK_j^{\mathrm e}),
\end{align*}
so a loss in the copy step, which compares $\cK_j$ with the even span $\cK_j^{\mathrm e}$, counts twice, and the even part and separation steps bound the overlap. Together, each doubling, from $\cK_j$ to $\cK_{2j}$, loses at most $2jV$ dimensions. Dividing by $2j$, the normalized dimension $\dim\cK_j/j$ drops by at most $V$ each time $j$ doubles. It starts at $S$ for $j=1$ and ends at most $D/2^L$ for $j=2^L$, since $\cK_{2^L}\subseteq\F^D$, and the $L$ doublings give the next lemma.

\begin{lemma}[Chain inequalities]\label{lem:chain}
Every configuration, over any field and of any dimension $D$, satisfies for every integer $L\ge0$
\begin{align}
S\le D/2^L+LV. \label{eq:chain}
\end{align}
In particular, $S=0$ if $V=0$.
\end{lemma}

\begin{proof}
\emph{Copy.} By the definition of $v_{\Sm}$, the subspace $\{\bx\in\cS:\Sm\bx\in\cS\}$ has dimension $S-v_{\Sm}$, and its image under $\Sm$ is $\Sm\cS\cap\cS$. Since $\Sm$ is invertible, $\dim(\Sm\cS\cap\cS)=S-v_{\Sm}$ and $\dim\Sm\cS=S$, so $\dim(\Sm\cS+\cS)=S+S-(S-v_{\Sm})=S+v_{\Sm}$. Let $\cJ_{\Sm}$ be a complement of $\cS$ in $\Sm\cS+\cS$; then $\Sm\cS\subseteq\cS+\cJ_{\Sm}$ and $\dim\cJ_{\Sm}=v_{\Sm}$. Let $\cJ_{\times}$ be the column space of $\Sm\T-\T^2\Sm$, so $\dim\cJ_{\times}=\rank(\Sm\T-\T^2\Sm)=v_{\times}$. Since $\cK_{j+1}=\cS+\T\cK_j$ and $\Sm\T\bx=\T^2\Sm\bx+(\Sm\T-\T^2\Sm)\bx$,
\begin{align*}
\Sm\cK_{j+1}\subseteq\cS+\cJ_{\Sm}+\T^2\Sm\cK_j+\cJ_{\times}.
\end{align*}
Starting from $\Sm\cK_1=\Sm\cS\subseteq\cS+\cJ_{\Sm}$, induction on $j$ gives
\begin{align*}
\Sm\cK_j\subseteq\cK_j^{\mathrm e}+\sum_{i=0}^{j-1}\T^{2i}\cJ_{\Sm}+\sum_{i=0}^{j-2}\T^{2i}\cJ_{\times},
\end{align*}
where the last sum is $\{\boldsymbol 0\}$ for $j=1$: applying the step above to this inclusion turns $\cS+\T^2\cK_j^{\mathrm e}$ into $\cK_{j+1}^{\mathrm e}$ and adds one more term to each sum. The $j$ terms $\T^{2i}\cJ_{\Sm}$ come from the added copies of $\cS$ and the $j-1$ terms $\T^{2i}\cJ_{\times}$ from the applications of $\T$. Since $\Sm$ is invertible, $\dim\cK_j=\dim\Sm\cK_j$, and taking dimensions,
\begin{align*}
\dim\cK_j\le\dim\cK_j^{\mathrm e}+jv_{\Sm}+(j-1)v_{\times}.
\end{align*}

\emph{Even part in $\cP$.} For a subspace $\cX$, let $\eta(\cX)=\dim\cX-\dim(\cX\cap\cP)$, the number of dimensions of $\cX$ outside $\cP$; it does not decrease when $\cX$ grows, $\eta(\cX+\cX')\le\eta(\cX)+\eta(\cX')$, and $\eta(\cX)\le\dim\cX$. In particular $\eta(\cS)=v_{\cS}$, and $\eta(\T^2\cP)=v_{\cP}$ since $\T^2$ is invertible. The even spans satisfy $\cK_1^{\mathrm e}=\cS$ and $\cK_{j+1}^{\mathrm e}=\cS+\T^2\cK_j^{\mathrm e}$. Write $\cK_j^{\mathrm e}=(\cK_j^{\mathrm e}\cap\cP)\oplus\cY_j$ with $\dim\cY_j=\eta(\cK_j^{\mathrm e})$. Since $\T^2(\cK_j^{\mathrm e}\cap\cP)\subseteq\T^2\cP$,
\begin{align*}
\eta(\cK_{j+1}^{\mathrm e})\le\eta(\cS)+\eta\big(\T^2(\cK_j^{\mathrm e}\cap\cP)\big)+\eta(\T^2\cY_j)\le v_{\cS}+v_{\cP}+\eta(\cK_j^{\mathrm e}).
\end{align*}
Each step adds at most $v_{\cS}$ dimensions outside $\cP$ from the added $\cS$, and at most $v_{\cP}$ from applying $\T^2$ to the part already inside $\cP$. Starting from $\eta(\cK_1^{\mathrm e})=v_{\cS}$,
\begin{align*}
\eta(\cK_j^{\mathrm e})\le jv_{\cS}+(j-1)v_{\cP}.
\end{align*}

\emph{Separation.} Let $\cK_j^{\cap}=\cK_j^{\mathrm e}\cap\T\cK_j^{\mathrm e}$. Since $\cK_j^{\cap}\subseteq\cK_j^{\mathrm e}$, $\dim\cK_j^{\cap}-\dim(\cK_j^{\cap}\cap\cP)=\eta(\cK_j^{\cap})\le\eta(\cK_j^{\mathrm e})$. Since $\cK_j^{\cap}\subseteq\T\cK_j^{\mathrm e}$ and $\T$ is invertible, $\dim\cK_j^{\cap}-\dim(\cK_j^{\cap}\cap\T\cP)\le\dim\T\cK_j^{\mathrm e}-\dim(\T\cK_j^{\mathrm e}\cap\T\cP)=\eta(\cK_j^{\mathrm e})$. The intersection of $\cK_j^{\cap}\cap\cP$ and $\cK_j^{\cap}\cap\T\cP$ inside $\cK_j^{\cap}$ has dimension at least $\dim\cK_j^{\cap}-2\eta(\cK_j^{\mathrm e})$ and lies in $\cP\cap\T\cP$. Thus
\begin{align*}
\dim\cK_j^{\cap}\le2\eta(\cK_j^{\mathrm e})+v_{\cap}\le2jv_{\cS}+2(j-1)v_{\cP}+v_{\cap}.
\end{align*}

\emph{Counting.} By \eqref{eq:split2}, the equality $\dim\T\cK_j^{\mathrm e}=\dim\cK_j^{\mathrm e}$ ($\T$ invertible), and the copy and separation bounds,
\begin{align*}
\dim\cK_{2j}&=2\dim\cK_j^{\mathrm e}-\dim\cK_j^{\cap}\\
&\ge2\dim\cK_j-2jv_{\Sm}-2(j-1)v_{\times}-2jv_{\cS}-2(j-1)v_{\cP}-v_{\cap}\ge2\dim\cK_j-2jV,
\end{align*}
since each term of $V$ appears with coefficient at most $2j$. Dividing by $2j$, $\dim\cK_{2j}/(2j)\ge\dim\cK_j/j-V$. Starting from $\dim\cK_1/1=S$ and applying this with $j=2^{\ell-1}$ for $\ell=1,\ldots,L$, $\dim\cK_{2^L}/2^L\ge S-LV$, while $\dim\cK_{2^L}\le D$. This proves \eqref{eq:chain}. If $V=0$, then $S\le D/2^L$ for every $L$, so $S=0$.
\end{proof}

\subsection{Parity bound}\label{sec:parity}

This subsection is used only for Corollary~\ref{prop:nonattained}. Lemma~\ref{lem:parity} makes two separate claims about the parity dimension. Since the parity subspace and its translate overlap in at most $V$ dimensions, $\cP$ has dimension at most $(D+V)/2$; and at exactly zero violation, $\cP=\{\boldsymbol 0\}$.

\begin{lemma}[Parity bound]\label{lem:parity}
For every configuration:
\begin{enumerate}[label=(\alph*),itemsep=1pt]
\item $2P\le D+V$;
\item if $V=0$, then $P=0$.
\end{enumerate}
\end{lemma}

\begin{proof}
\emph{(a) Upper bound.} Since $\dim\T\cP=P$, $\cP+\T\cP\subseteq\F^D$ and $v_{\cap}=\dim(\cP\cap\T\cP)$ by \eqref{eq:V},
\begin{align*}
2P=\dim\cP+\dim\T\cP=\dim(\cP+\T\cP)+\dim(\cP\cap\T\cP)\le D+v_{\cap}\le D+V.
\end{align*}

\emph{(b) Zero violation.} Let $V=0$, so all five conditions in \eqref{eq:rel} hold. We use three of them: $\Sm\T=\T^2\Sm$ (copy), i.e., $\T^2=\Sm\T\Sm^{-1}$; $\T^2\cP\subseteq\cP$ (even part); and $\cP\cap\T\cP=\{\boldsymbol 0\}$ (separation). For a matrix $\A$, let $\F[\A]=\mathrm{span}\{\I,\A,\A^2,\ldots\}$, a subspace of the $D\times D$ matrices.
\begin{itemize}[itemsep=1pt]
\item \emph{Equal dimensions.} The map $\Bm\mapsto\Sm\Bm\Sm^{-1}$ on $D\times D$ matrices is linear and invertible, with inverse $\Bm\mapsto\Sm^{-1}\Bm\Sm$, since $\Sm$ is invertible. It sends each power $\T^i$ to $\Sm\T^i\Sm^{-1}=(\Sm\T\Sm^{-1})^i=(\T^2)^i$, so it sends $\F[\T]$, the span of the powers of $\T$, to the span of the powers of $\T^2$, which is $\F[\T^2]$. An invertible linear map preserves dimension, so $\dim\F[\T^2]=\dim\F[\T]$.
\item \emph{$\T$ is a polynomial in $\T^2$.} Every power of $\T^2$ is a power of $\T$, so $\F[\T^2]\subseteq\F[\T]$; with equal dimensions, $\F[\T^2]=\F[\T]$. In particular $\T\in\F[\T^2]$, i.e., $\T$ is a linear combination of powers of $\T^2$.
\item \emph{$\cP$ vanishes.} Since $\T^2\cP\subseteq\cP$ (even part), every power of $\T^2$ maps $\cP$ into $\cP$, and so does $\T$. Thus $\T\cP\subseteq\cP$, and $\T\cP=\cP$ because $\T$ is invertible. Finally, $\cP=\cP\cap\T\cP=\{\boldsymbol 0\}$ by separation.\qedhere
\end{itemize}
\end{proof}

\begin{remark}[Intuition for Lemma~\ref{lem:parity}]
Part (a) says that a subspace and a translate that barely meet must share the space: two $P$-dimensional subspaces overlapping in $v_{\cap}$ dimensions fit in $\F^D$ only if $2P\le D+v_{\cap}$. Part (b) says that in finite dimension, $\T^2$ similar to $\T$ makes $\T$ a polynomial in $\T^2$, so whatever $\T^2$ keeps inside $\cP$, $\T$ keeps inside $\cP$ too.
\end{remark}

\section{Graphs of Matrices}\label{sec:graphs}

Sections~\ref{sec:graphs}--\ref{sec:closed} carry out the conversion of Lemma~\ref{lem:chain} into the linear rank inequalities \eqref{eq:valid}, with the three ingredients previewed in Section~\ref{sec:preview}: the encoding (Sections~\ref{sec:identities} and~\ref{sec:labels}), the penalty (Section~\ref{sec:penalties}) and the rounding (Section~\ref{sec:repair}), combined in Theorem~\ref{prop:valid}. This section gives the background they use.

The encoding needs the operations in the five conditions, applying a matrix to a subspace, multiplying two matrices and comparing two products, to become sums, intersections and dimensions of subspaces. The subspaces $\cS,\cP$ can be used as they are. The matrices $\T,\Sm$ are represented by their graphs, a standard object of linear algebra. One graph stores one matrix (Step~2). Storing the whole configuration at once is the design problem of Section~\ref{sec:circuit}.

We first show how a graph records a matrix (Steps~1--3), then how sums and intersections build new subspaces from it (Steps~4 and~5), and finally how dimensions of sums and intersections count the dimensions on which two matrices differ and on which a matrix sends one subspace into another (Steps~6 and~7).

\emph{Step 1: Copies of $\F^D$.} A graph keeps vectors and their images in separate copies of $\F^D$ (Step~2), and the composition rule of Step~4 uses a third copy, so we work in $(\F^D)^3$, with vectors $(\bx_0,\bx_1,\bx_2)$, $\bx_0,\bx_1,\bx_2\in\F^D$; until Step~4, only two positions are used. The \emph{axis} $\cE_i$ is the subspace of vectors that are $\boldsymbol 0$ except in position $i$; it is a copy of $\F^D$, and $(\F^D)^3=\cE_0\oplus\cE_1\oplus\cE_2$. For $\bx\in\F^D$, let $\bx^{(i)}$ be $\bx$ placed on axis $i$, i.e., the vector with $\bx$ in position $i$ and $\boldsymbol 0$ elsewhere; for a subspace $\cX\subseteq\F^D$, let $\cX^{(i)}=\{\bx^{(i)}:\bx\in\cX\}$.

\emph{Step 2: A matrix becomes a subspace.} The \emph{graph} of a map $\boldsymbol\psi:\F^D\to\F^D$ is the set $\{(\bx,\boldsymbol\psi(\bx)):\bx\in\F^D\}\subseteq\F^D\oplus\F^D$; it is a subspace exactly when $\boldsymbol\psi$ is linear~\cite[Section~3.E, Exercise~1]{Axler_LADR}. For a $D\times D$ matrix $\A$ and axes $i\ne j$, let
\begin{align*}
\cG_{ij}(\A)=\{\bx^{(i)}+(-\A\bx)^{(j)}:\ \bx\in\F^D\},
\end{align*}
the graph of the map $\bx\mapsto-\A\bx$, with vectors on axis $i$ and their images on axis $j$; we call it the graph of $\A$ from $i$ to $j$. The minus sign is a convention, explained in Step~4. The graph determines $\A$: for each $\bx\in\F^D$, exactly one vector of $\cG_{ij}(\A)$ has $\bx$ in position $i$, and its position $j$ is $-\A\bx$. Hence distinct matrices have distinct graphs. Since distinct $\bx$ give distinct vectors, $\dim\cG_{ij}(\A)=D$. We also call $\cG_{ij}(\A)$ the \emph{arrow} $\A$ from $i$ to $j$.

\begin{figure}[H]
\centering
\begin{tikzpicture}[scale=1.1, font=\small]
\draw[->] (-2.2,0) -- (2.4,0) node[right] {$\cE_0$};
\draw[->] (0,-2.2) -- (0,2.2) node[above] {$\cE_1$};
\draw[thick, blue!60!black] (-1.1,2.2) node[above left] {$\cG_{01}(2)$} -- (1.1,-2.2);
\draw[thick, red!70!black] (-2.2,1.1) node[left] {$\cG_{01}(1/2)$} -- (2.2,-1.1);
\fill (1,-2) circle (1.5pt) node[right] {$(1,-2)$};
\fill (2,-1) circle (1.5pt) node[above right] {$(2,-1)$};
\end{tikzpicture}
\caption{Graphs for $D=1$: the graph of the number $\lambda$ is the line through $(1,-\lambda)$. The two graphs are different lines, so their sum is the whole plane, of dimension $2=1+\rank(2-1/2)$ (Step~6).}
\label{fig:graph1}
\end{figure}
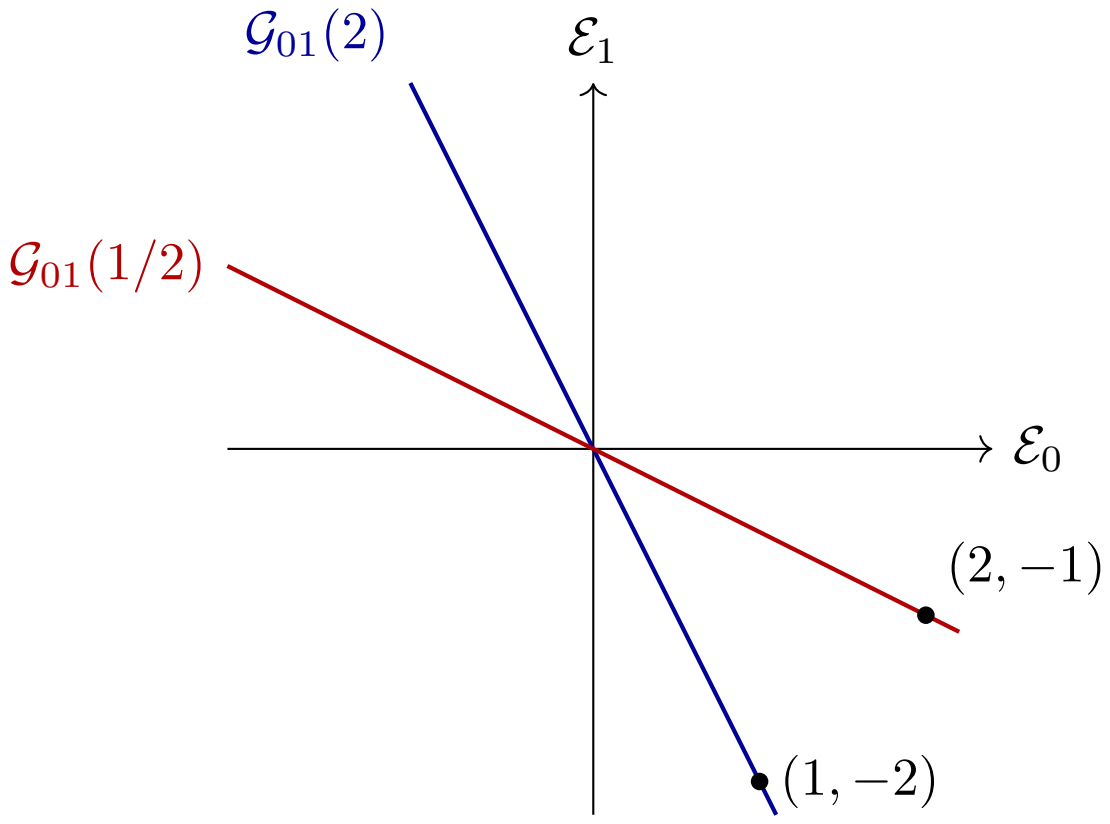

Figure~\ref{fig:graph1} shows the case $D=1$ over the real numbers, with only the two axes $\cE_0,\cE_1$. A $1\times1$ matrix is a number $\lambda$, the axes are the two coordinate lines of the plane (a line is a subspace of dimension $1$, and here the plane is the whole space, of dimension $2$), and $\cG_{01}(\lambda)$ is the line through $(1,-\lambda)$. Every line through the origin other than $\cE_1$ is the graph of exactly one number.

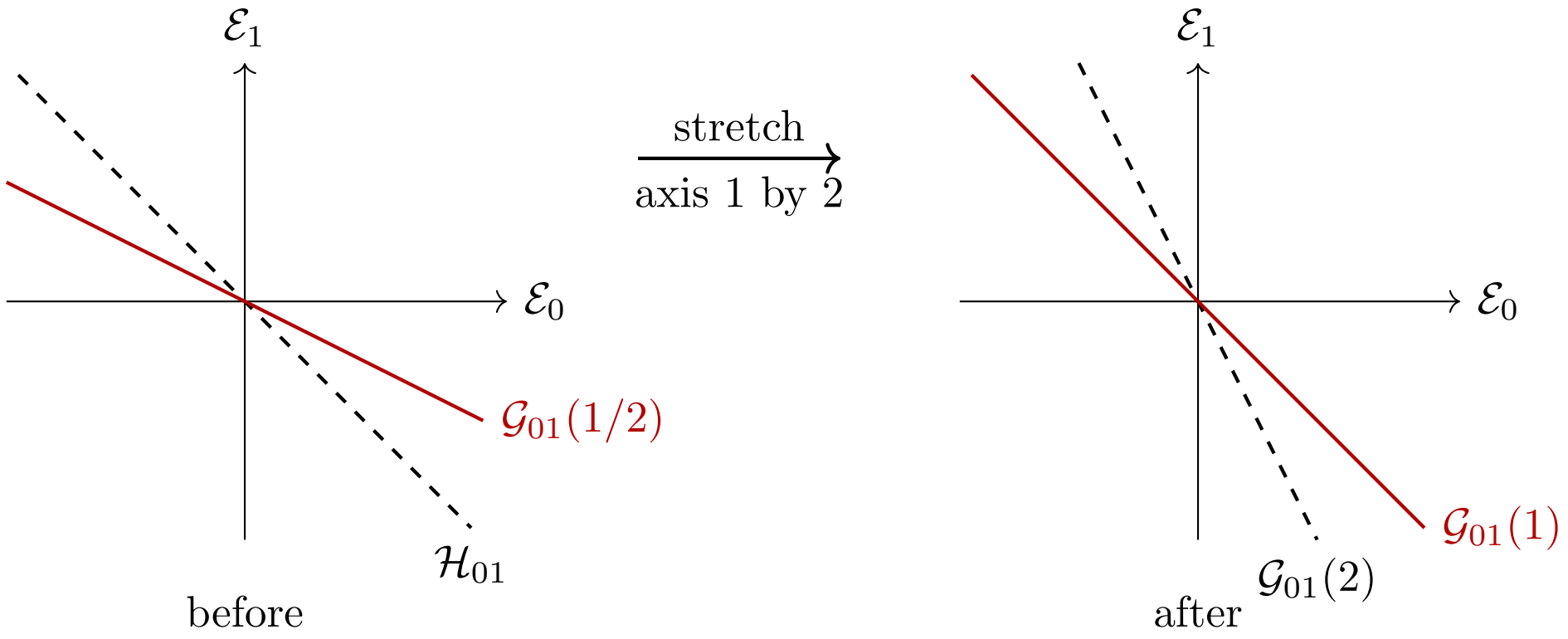
\begin{figure}[H]
\centering
\begin{tikzpicture}[scale=0.95, font=\small]
\begin{scope}
\draw[->] (-2,0) -- (2.2,0) node[right] {$\cE_0$};
\draw[->] (0,-2) -- (0,2) node[above] {$\cE_1$};
\draw[thick, dashed] (-1.9,1.9) -- (1.9,-1.9) node[below] {$\cH_{01}$};
\draw[thick, red!70!black] (-2,1) -- (2,-1) node[right] {$\cG_{01}(1/2)$};
\node at (0,-2.6) {before};
\end{scope}
\draw[->, thick] (3.3,1.2) -- node[above] {stretch} node[below] {axis $1$ by $2$} (5.0,1.2);
\begin{scope}[xshift=8cm]
\draw[->] (-2,0) -- (2.2,0) node[right] {$\cE_0$};
\draw[->] (0,-2) -- (0,2) node[above] {$\cE_1$};
\draw[thick, dashed] (-1,2) -- (1,-2) node[below] {$\cG_{01}(2)$};
\draw[thick, red!70!black] (-1.9,1.9) -- (1.9,-1.9) node[right] {$\cG_{01}(1)$};
\node at (0,-2.6) {after};
\end{scope}
\end{tikzpicture}
\caption{Stretching axis $1$ alone by $2$, for $D=1$: the graph of $1/2$ (red) and the identity line (dashed) both move.}
\label{fig:scale}
\end{figure}

\emph{Step 3: Common coordinates.} The two axes are separate copies of $\F^D$, and the graph alone does not say which vector on axis $1$ is the same as a given vector on axis $0$. This matters because arrangements related by an invertible matrix of the whole space have the same rank vector. If every vector $\bx$ is written in new coordinates as $\Q\bx$, with $\Q$ invertible, then $\A$ is written as $\Q\A\Q^{-1}$, since $\Q\A\Q^{-1}(\Q\bx)=\Q(\A\bx)$; this is the same matrix in new coordinates. We show that four subspaces determine $\A$ up to such a change: $\cE_0$, $\cE_1$, the graph $\cG_{01}(\A)$, and the \emph{identity arrow}
\begin{align*}
\cH_{01}=\cG_{01}(\I)=\{\mbox{vectors with $\bx$ in position $0$, $-\bx$ in position $1$ and $\boldsymbol 0$ in position $2$}:\ \bx\in\F^D\},
\end{align*}
all inside $\cE_0+\cE_1$, of dimension $2D$. In general, $\cH_{ij}=\cG_{ij}(\I)$ is the identity arrow between axes $i$ and $j$. An invertible matrix of $\cE_0+\cE_1$ that sends each axis to itself acts by an invertible matrix $\Q_0$ on axis $0$ and $\Q_1$ on axis $1$; it sends $(\bx,-\A\bx)$ to $(\Q_0\bx,-\Q_1\A\bx)$, so it sends $\cG_{01}(\A)$ to $\cG_{01}(\Q_1\A\Q_0^{-1})$.
\begin{itemize}[itemsep=1pt]
\item Without $\cH_{01}$: for invertible $\A$, the matrix $\Q_1\A\Q_0^{-1}$ can be any invertible matrix, so $\cE_0,\cE_1,\cG_{01}(\A)$ do not distinguish one invertible matrix from another.
\item With $\cH_{01}$: the same matrix sends $\cH_{01}$ to $\cG_{01}(\Q_1\Q_0^{-1})$, which is $\cH_{01}$ again only if $\Q_1=\Q_0$. Write $\Q$ for both. Then $\cG_{01}(\A)$ goes to $\cG_{01}(\Q\A\Q^{-1})$. Hence the arrangements $\cE_0,\cE_1,\cH_{01},\cG_{01}(\A)$ and $\cE_0,\cE_1,\cH_{01},\cG_{01}(\A')$ are related by an invertible matrix exactly when $\A'=\Q\A\Q^{-1}$ for an invertible $\Q$.
\end{itemize}
The identity arrow plays the role of a common scale on the two axes. Figure~\ref{fig:scale} shows this for $D=1$, where the four subspaces are lines through the origin and $\cH_{01}$ is the identity line through $(1,-1)$: stretching axis $1$ alone by $2$ ($\Q_0=1$, $\Q_1=2$) turns the graph of $1/2$ into the graph of $1$, but it also moves the identity line to the graph of $2$, which reveals the stretch. A change of coordinates that keeps the identity line scales both axes by the same factor, and for $D=1$ such a change, multiplication of both axes by the same number $q\ne0$, maps each graph $\cG_{01}(\lambda)$ to itself, since $q\lambda q^{-1}=\lambda$.\footnote{This is an instance of the four subspace problem of representation theory, the classification of four subspaces of a space up to invertible maps of the space~\cite{GelfandPonomarev}: four subspaces of the form $\cE_0,\cE_1,\cH_{01},\cG_{01}(\A)$ are classified exactly by $\A$ up to similarity. For $D=1$ they are four lines through the origin of the plane, and when the four lines are distinct, $\lambda\notin\{0,1\}$, the number $\lambda$ is determined by their cross-ratio. The role of the cross-ratio in the capacity of distributed linear computation is studied in~\cite{Sun_crossratio}.}

More matrices and subspaces cost one subspace each. A subspace $\cX\subseteq\F^D$ is stored as $\cX^{(0)}$, which the same matrix sends to $(\Q\cX)^{(0)}$. A second matrix $\Bm$ is stored as $\cG_{01}(\Bm)$, which goes to $\cG_{01}(\Q\Bm\Q^{-1})$ with the same $\Q$, because $\cE_0,\cE_1,\cH_{01}$ are shared. So matrices and subspaces stored on the same axes are stored up to one common change of basis: the arrangement determines them up to such a change. Its rank vector, however, records only dimensions and can lose information about the matrices. For example, over the real numbers with $D=1$, the four lines $\cE_0,\cE_1,\cH_{01},\cG_{01}(\lambda)$ have the same rank vector for every $\lambda\notin\{0,1\}$, since any two of the four distinct lines span the plane. Section~\ref{sec:circuit} therefore adds the graphs and copies of subspaces needed to express each of the five terms of $V$ as a linear combination of rank coordinates.

\emph{Step 4: Compose two matrices.} Products such as $\Sm\T$ are not stored directly, so they must be built from graphs by sums and intersections. This is where the third copy of $\F^D$ is used: the first matrix goes from axis $0$ to axis $1$, the second from axis $1$ to axis $2$, and the product from axis $0$ to axis $2$. Take a vector $(\bx,-\A\bx,\boldsymbol 0)$ of $\cG_{01}(\A)$ and a vector $(\boldsymbol 0,\boldsymbol y,-\Bm\boldsymbol y)$ of $\cG_{12}(\Bm)$. Their sum
\begin{align*}
(\bx,\ -\A\bx+\boldsymbol y,\ -\Bm\boldsymbol y)
\end{align*}
has middle coordinate $\boldsymbol 0$ exactly when $\boldsymbol y=\A\bx$, so the second matrix acts on $\A\bx$; the sum then equals $(\bx,\boldsymbol 0,-\Bm\A\bx)$, a vector of $\cG_{02}(\Bm\A)$, and every vector of $\cG_{02}(\Bm\A)$ arises in this way. So intersecting the sum $\cG_{01}(\A)+\cG_{12}(\Bm)$ with $\cE_0+\cE_2$ gives exactly $\cG_{02}(\Bm\A)$. The minus sign in Step~2 makes the middle coordinate cancel; without it, the sum would have middle coordinate $\A\bx+\boldsymbol y$, and the matching would require $\boldsymbol y=-\A\bx$, giving the graph of $-\Bm\A$. Note the order: following $\A$ from $0$ to $1$ and then $\Bm$ from $1$ to $2$ gives $\Bm\A$, so the arrow followed first is the factor written on the right. The same argument on any axes $\{i,j,k\}=\{0,1,2\}$ gives
\begin{align}
(\cG_{ij}(\A)+\cG_{jk}(\Bm))\cap(\cE_i+\cE_k)=\cG_{ik}(\Bm\A).\label{eq:compose}
\end{align}

\emph{Step 5: Copy a subspace to another axis.} A subspace on axis $i$ says nothing by itself about axis $j$. The identity arrow $\cH_{ij}$ of Step~3 links the two axes; $\cH_{ij}=\cH_{ji}$, so it can be followed in both directions. A vector of $\cX^{(i)}+\cH_{ij}$ is $\boldsymbol u+\bx$ in position $i$ and $-\bx$ in position $j$ with $\boldsymbol u\in\cX$; it lies in $\cE_j$ exactly when $\bx=-\boldsymbol u$, and then it is $\boldsymbol u$ in position $j$. So
\begin{align}
(\cX^{(i)}+\cH_{ij})\cap\cE_j=\cX^{(j)}.\label{eq:copy}
\end{align} Composing with identity arrows by \eqref{eq:compose} moves a graph between axes in the same way.

\emph{Step 6: Compare two matrices.} Two graphs $\cG_{ij}(\A)$ and $\cG_{ij}(\Bm)$ between the same axes share exactly the vectors with $\bx$ in position $i$ and $\A\bx=\Bm\bx$. Their intersection therefore has dimension $D-\rank(\A-\Bm)$, the dimension of the nullspace of $\A-\Bm$, and their sum has dimension $D+D-(D-\rank(\A-\Bm))=D+\rank(\A-\Bm)$. Since $\dim\cG_{ij}(\Bm)=D$,
\begin{align}
\dim(\cG_{ij}(\A)+\cG_{ij}(\Bm))-\dim\cG_{ij}(\Bm)=\rank(\A-\Bm):\label{eq:measure1}
\end{align}
the number of dimensions in which $\A$ and $\Bm$ differ is a dimension of a sum minus $D$. In Figure~\ref{fig:graph1}, equal numbers give the same line (sum of dimension $1$), and different numbers give two lines that span the plane (sum of dimension $2$). The term $v_{\times}=\rank(\Sm\T-\T^2\Sm)$ is counted in this way, once $\Sm\T$ and $\T^2\Sm$ are graphs between the same axes.

\emph{Step 7: Apply a matrix to a subspace.} Let $\cX,\cY\subseteq\F^D$. A vector of $\cG_{ij}(\A)$, with $\bx$ in position $i$ and $-\A\bx$ in position $j$, lies in $\cX^{(i)}+\cY^{(j)}$ exactly when $\bx\in\cX$ and $\A\bx\in\cY$. Hence
\begin{align}
\dim\big(\cG_{ij}(\A)\cap(\cX^{(i)}+\cY^{(j)})\big)=\dim\{\bx\in\cX:\ \A\bx\in\cY\}.\label{eq:measure}
\end{align}
The right side counts the dimensions of $\cX$ that $\A$ sends into $\cY$. The left side is the dimension of the intersection of a graph with a sum of two subspaces of the arrangement, and since the dimension of an intersection of two subspaces is the sum of their dimensions minus the dimension of their sum, it is a linear combination of three rank coordinates. The terms $v_{\Sm}$, $v_{\cP}$ and $v_{\cap}$ are counted in this way: for $v_{\Sm}$, take $\A=\Sm$ and $\cX=\cY=\cS$.

\emph{Summary.} The following lemma records the four identities of Steps~4--7: composition \eqref{eq:compose}, copying \eqref{eq:copy}, comparison \eqref{eq:measure1} and application \eqref{eq:measure}. Their derivations use only vector arithmetic, which is the same over every field. Sections~\ref{sec:circuit} and~\ref{sec:closed} use this section only through these four identities, together with the notation and the identity arrows of Steps~1--3.

\begin{lemma}[Graph identities]\label{lem:identities}
For $\{i,j,k\}=\{0,1,2\}$, matrices $\A,\Bm$, subspaces $\cX,\cY\subseteq\F^D$ and every field, the identities \eqref{eq:compose}--\eqref{eq:measure} hold.
\end{lemma}

\section{Encoding a Configuration by Subspaces}\label{sec:circuit}

This section provides the encoding and the penalty, two of the three ingredients of the conversion (Section~\ref{sec:preview}). A single graph stores a single matrix (Section~\ref{sec:graphs}). The design problem here is to store the whole configuration at once and consistently: the two matrices and the two subspaces in common coordinates, and, for each term of $V$, the products and copies it compares, on common axes, so that \eqref{eq:measure1} and \eqref{eq:measure} apply. The encoding requires no relation among $\T,\Sm,\cS,\cP$: every configuration has an encoding, and the five conditions enter only through $V$. The encoding uses $20$ subspaces, so that every matrix product and every copy of a subspace has its own subspace. The encoding serves both parts of Figure~\ref{fig:structure}: by itself it turns the cycle configurations into points of the cone, and with the rounding of Section~\ref{sec:closed} it carries Lemma~\ref{lem:chain} to the linear rank cone. Section~\ref{sec:identities} defines the encoding, Section~\ref{sec:labels} the linear functions $D$, $S$, $P$, $V$, and Section~\ref{sec:penalties} the penalty $\Delta$. Section~\ref{sec:closed} provides the third ingredient, rounding, and completes the conversion.

\subsection{The encoding}\label{sec:identities}

The encoding uses the axes $\cE_0,\cE_1,\cE_2$, the graphs $\cG_{ij}(\A)$, the identity arrows $\cH_{ij}$ and the placed subspaces $\cX^{(i)}$ of Section~\ref{sec:graphs}, builds new subspaces by \eqref{eq:compose} and \eqref{eq:copy}, and computes dimensions by \eqref{eq:measure1} and \eqref{eq:measure}.

\emph{Nine inputs store the configuration.} We add the inputs one at a time.
\begin{enumerate}[itemsep=1pt]
\item \emph{One matrix.} $\cE_0,\cE_1,\cH_{01},\cG_{01}(\T)$ store $\T$ up to change of basis, and $D=\dim\cE_0$.
\item \emph{One subspace.} Adding $\cS^{(0)}$ stores the pair $(\T,\cS)$ up to a common change of basis.
\item \emph{Two matrices and two subspaces.} Adding $\cG_{01}(\Sm)$ and $\cP^{(0)}$ stores $(\T,\Sm;\cS,\cP)$ up to a common change of basis $\Q$, i.e., the configuration $(\F^D;\Q\T\Q^{-1},\Q\Sm\Q^{-1};\Q\cS,\Q\cP)$, which has the same $D$, $S$, $P$ and $V$. These seven subspaces lie in $\cE_0+\cE_1$, of dimension $2D$.
\item \emph{A third axis.} Seven subspaces store the configuration, but the products $\Sm\T$, $\T^2$, $\T^2\Sm$ use the third coordinate position of the composition rule \eqref{eq:compose}. Adding $\cE_2$ and the identity arrow $\cH_{12}$ provides it, and $\cH_{12}$ makes the change of basis on axis $2$ the same $\Q$. The nine inputs span $(\F^D)^3$, of dimension $3D$. No fourth copy is needed: each product is formed from two factors at a time, $\T^2$ from $\T$ and $\T$, then $\Sm\T$ and $\T^2\Sm$, so each composition uses three positions, as listed in Table~\ref{tab:labels}.
\end{enumerate}

\begin{figure}[b]
\centering
\begin{tikzpicture}[font=\small, >={Stealth[length=2.2mm]},
  nd/.style={circle, draw, minimum size=10mm, inner sep=0pt},
  gate/.style={blue!60!black}]
\newcommand{\ix}[1]{\,{\color{black!55}\scriptstyle(\cU_{#1})}}
\node[nd] (a) at (0,0) {$\cE_0$};
\node[nd] (b) at (6.6,0) {$\cE_1$};
\node[nd] (c) at (13.2,0) {$\cE_2$};
\node[below=0.5mm of a, black!60] {\scriptsize$\cU_{1}$};
\node[below=0.5mm of b, black!60] {\scriptsize$\cU_{2}$};
\node[below=0.5mm of c, black!60] {\scriptsize$\cU_{3}$};
\draw[->, thick] (a) -- node[above] {$\I\ix4,\ \T\ix6,\ \Sm\ix7$} (b);
\draw[->, thick] (b) -- node[above] {$\I\ix5,\ {\color{blue!60!black}\T\ix{13},\ \Sm\ix{11},\ \T^2\ix{16}}$} (c);
\draw[->, thick, gate] (a) to[bend right=22] node[below] {$\T\ix{12},\ \Sm\ix{10},\ \Sm\T\ix{14},\ \T^2\ix{15},\ \T^2\Sm\ix{17}$} (c);
\node[above=1mm of a] {$\cS^{(0)}\ix8,\ \cP^{(0)}\ix9$};
\node[above=1mm of b, gate] {$\cS^{(1)}\ix{18},\ \cP^{(1)}\ix{19}$};
\node[above=1mm of c, gate] {$\cP^{(2)}\ix{20}$};
\end{tikzpicture}
\caption{The encoding of a configuration: $3$ axes (nodes), $12$ graphs (a label $\A$ on the arrow from $i$ to $j$ is the graph $\cG_{ij}(\A)$, and $\I$ is $\cH_{ij}$) and $5$ subspaces on the axes. Inputs are black and gate outputs (Definition~\ref{def:encoding}) are blue. In gray, each subspace is also named $\cU_n$ as in Table~\ref{tab:labels}.}
\label{fig:encoding}
\end{figure}
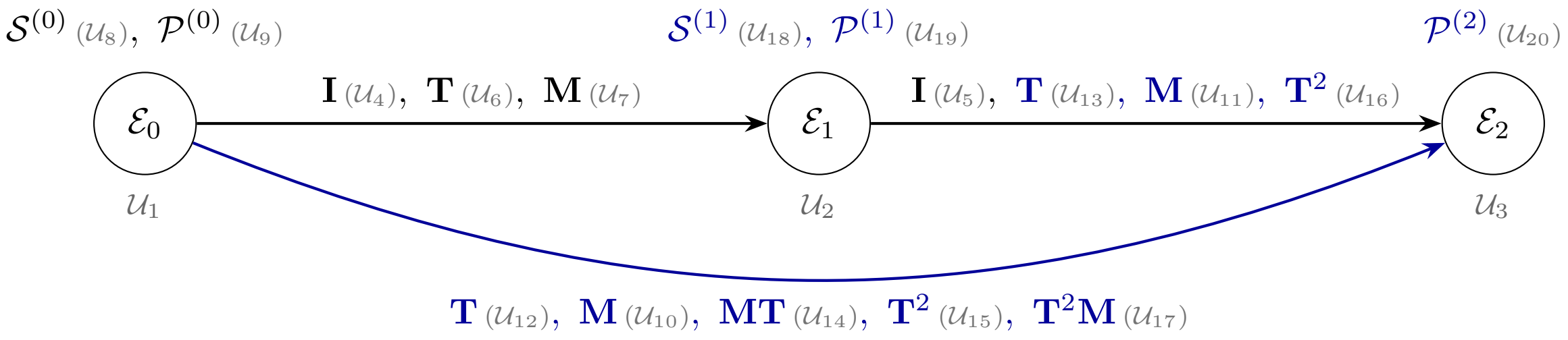

\emph{Eleven more subspaces let us express the five terms in rank coordinates.} Recall that a rank coordinate is the dimension of a sum of subspaces of the arrangement. We include the intermediate graphs and subspace copies used by the formulas for the five terms, so that each term can be computed from dimensions of sums and at most one intersection. Table~\ref{tab:measure} lists what each term counts and which subspaces it uses, with the indices $n$ of Table~\ref{tab:labels}.
\begin{itemize}[itemsep=1pt]
\item $v_{\cS}$ uses only inputs.
\item $v_{\Sm}$ and $v_{\cap}$ compare the image of a subspace on axis $0$ under an arrow from $0$ to $1$ with $\cS$ and $\cP$ on axis $1$, the copies $\cS^{(1)}$ and $\cP^{(1)}$.
\item $v_{\cP}$ does the same with the arrow $\T^2$ from $0$ to $2$ and the copy $\cP^{(2)}$.
\item $v_{\times}$ compares the arrows $\Sm\T$ and $\T^2\Sm$ from $0$ to $2$.
\end{itemize}
By \eqref{eq:compose}, a product is a two-step path $0\to1\to2$, so its left factor is used as an arrow from $1$ to $2$: $\Sm\T$ needs $\cG_{12}(\Sm)$, $\T^2$ needs $\cG_{12}(\T)$, and $\T^2\Sm$ needs $\cG_{12}(\T^2)$. An arrow from $0$ to $1$ is moved to an arrow from $1$ to $2$ with the same label in two steps, using the identity arrows: first along $0\to1\to2$, which gives the arrow from $0$ to $2$, and then along $1\to0\to2$; $\T^2$ is already an arrow from $0$ to $2$ and needs only the second step. Altogether this gives eight graphs, namely $\Sm$, $\T$ and $\T^2$ from $0$ to $2$ and from $1$ to $2$, and $\Sm\T$, $\T^2\Sm$ from $0$ to $2$; with the three copies, eleven subspaces. Each is built by a gate: it is the intersection of two sums of earlier subspaces, its parents, by \eqref{eq:compose} or \eqref{eq:copy} (Definition~\ref{def:encoding}). Figure~\ref{fig:encoding} shows the arrangement, and Table~\ref{tab:labels} gives the order in which it is built.

\begin{table}[t]
\centering
\setlength{\tabcolsep}{5pt}\small
\begin{tabular}{@{}rlllc@{}}
\toprule
$n$ & $\cU_n$ & built as & by & depth\\
\midrule
1--3 & $\cE_0,\ \cE_1,\ \cE_2$ & input &  & 0\\
4, 5 & $\cH_{01},\ \cH_{12}$ & input &  & 0\\
6, 7 & $\cG_{01}(\T),\ \cG_{01}(\Sm)$ & input &  & 0\\
8, 9 & $\cS^{(0)},\ \cP^{(0)}$ & input &  & 0\\
\midrule
10 & $\cG_{02}(\Sm)$ & $(\cG_{01}(\Sm)+\cH_{12})\cap(\cE_0+\cE_2)$ & \eqref{eq:compose} & 1\\
11 & $\cG_{12}(\Sm)$ & $(\cH_{01}+\cG_{02}(\Sm))\cap(\cE_1+\cE_2)$ & \eqref{eq:compose} & 2\\
12 & $\cG_{02}(\T)$ & $(\cG_{01}(\T)+\cH_{12})\cap(\cE_0+\cE_2)$ & \eqref{eq:compose} & 1\\
13 & $\cG_{12}(\T)$ & $(\cH_{01}+\cG_{02}(\T))\cap(\cE_1+\cE_2)$ & \eqref{eq:compose} & 2\\
14 & $\cG_{02}(\Sm\T)$ & $(\cG_{01}(\T)+\cG_{12}(\Sm))\cap(\cE_0+\cE_2)$ & \eqref{eq:compose} & 3\\
15 & $\cG_{02}(\T^2)$ & $(\cG_{01}(\T)+\cG_{12}(\T))\cap(\cE_0+\cE_2)$ & \eqref{eq:compose} & 3\\
16 & $\cG_{12}(\T^2)$ & $(\cH_{01}+\cG_{02}(\T^2))\cap(\cE_1+\cE_2)$ & \eqref{eq:compose} & 4\\
17 & $\cG_{02}(\T^2\Sm)$ & $(\cG_{01}(\Sm)+\cG_{12}(\T^2))\cap(\cE_0+\cE_2)$ & \eqref{eq:compose} & 5\\
18 & $\cS^{(1)}$ & $(\cS^{(0)}+\cH_{01})\cap\cE_1$ & \eqref{eq:copy} & 1\\
19 & $\cP^{(1)}$ & $(\cP^{(0)}+\cH_{01})\cap\cE_1$ & \eqref{eq:copy} & 1\\
20 & $\cP^{(2)}$ & $(\cP^{(1)}+\cH_{12})\cap\cE_2$ & \eqref{eq:copy} & 2\\
\bottomrule
\end{tabular}
\caption{The $20$ subspaces $\cU_1,\ldots,\cU_{20}$ of the encoding, in the order in which they are built; Figure~\ref{fig:encoding} shows where each lies. Each gate output is the intersection of two sums of earlier subspaces. These two sums are its parents, and the intersection equals $\cU_n$ by the identity cited in the ``by'' column. Rows $10$--$13$ and $16$ move a graph to other axes, so that each product in rows $14$, $15$ and $17$ has one factor from $0$ to $1$ and the other from $1$ to $2$. They use \eqref{eq:compose} with one factor equal to $\I$, e.g., $\cG_{02}(\Sm)=\cG_{02}(\I\Sm)$ follows $\Sm$ from $0$ to $1$ and then $\I$ from $1$ to $2$; $\cH_{01}$ is used both from $0$ to $1$ and from $1$ to $0$, since $\cH_{10}=\cH_{01}$. The last column gives the depth (Definition~\ref{def:encoding}); the deepest gate output, $\cG_{02}(\T^2\Sm)$, has depth $5$.}
\label{tab:labels}
\end{table}

\begin{definition}[Encoding]\label{def:encoding}
The \emph{encoding} of a configuration $(\F^D;\T,\Sm;\cS,\cP)$ is the arrangement $\cU_1,\ldots,\cU_{20}$ of the subspaces of $(\F^D)^3$ listed in Table~\ref{tab:labels}: the $9$ \emph{inputs} $\cE_0$, $\cE_1$, $\cE_2$, $\cH_{01}$, $\cH_{12}$, $\cG_{01}(\T)$, $\cG_{01}(\Sm)$, $\cS^{(0)}$, $\cP^{(0)}$, and the $11$ \emph{gate outputs} listed there. A \emph{gate} builds a gate output as the intersection $\cX\cap\cY$ of two sums $\cX,\cY$ of earlier subspaces, its \emph{parents}. The \emph{depth} of an input is $0$, and the depth of a gate output is one more than the largest depth of the subspaces in its parents.
\end{definition}

The names follow circuit language: the inputs are given, and each gate computes its output from earlier subspaces by the same two operations, a sum and an intersection, in a fixed order.

\begin{table}[t]
\centering
\setlength{\tabcolsep}{4pt}\small
\begin{tabular}{@{}lll@{}}
\toprule
Term & What is counted on the encoding & Uses $\cU_n$, $n=$\\
\midrule
$v_{\times}$ & the rank of $\Sm\T-\T^2\Sm$, from the two arrows $\Sm\T$ and $\T^2\Sm$ from $0$ to $2$ & $14,17$\\
$v_{\Sm}$ & the dimensions of $\cS^{(0)}$ that the arrow $\Sm$ from $0$ to $1$ sends outside $\cS^{(1)}$ & $7,8,18$\\
$v_{\cS}$ & the dimensions of $\cS^{(0)}$ outside $\cP^{(0)}$ & $8,9$\\
$v_{\cP}$ & the dimensions of $\cP^{(0)}$ that the arrow $\T^2$ from $0$ to $2$ sends outside $\cP^{(2)}$ & $9,15,20$\\
$v_{\cap}$ & the dimensions of $\cP^{(0)}$ that the arrow $\T$ from $0$ to $1$ sends into $\cP^{(1)}$ & $6,9,19$\\
\bottomrule
\end{tabular}
\caption{The five terms of the violation and what is counted on the encoding for each, and the subspaces used (indices $n$ as in Table~\ref{tab:labels}).}
\label{tab:measure}
\end{table}

Since a rank vector does not change when an invertible linear map is applied to the whole ambient space, we say that an arrangement in any space is the encoding of a configuration if such a map, from the span of its subspaces to $(\F^D)^3$, takes it to that encoding; in particular, $(\F^D;\T,\Sm;\cS,\cP)$ and its change of basis $(\F^D;\Q\T\Q^{-1},\Q\Sm\Q^{-1};\Q\cS,\Q\cP)$, $\Q$ invertible, have encodings with the same rank vector. The \emph{cycle encodings} are the encodings of the configurations of Lemma~\ref{lem:witness}.

As an example of a gate, the gate for the product $\Sm\T$ follows the path $0\to1\to2$, first the arrow $\T$ and then the arrow $\Sm$; by \eqref{eq:compose},
\begin{align*}
\cG_{02}(\Sm\T)=\big(\cG_{01}(\T)+\cG_{12}(\Sm)\big)\cap(\cE_0+\cE_2),
\end{align*}
so its parents are the sums $\cG_{01}(\T)+\cG_{12}(\Sm)$ and $\cE_0+\cE_2$. Table~\ref{tab:labels} lists all $20$ subspaces with their indices $n$ and gives each gate output in this form, with its two parents.

\subsection{\texorpdfstring{The linear functions $D$, $S$, $P$ and $V$}{The linear functions D, S, P and V}}\label{sec:labels}

This subsection defines $D$, $S$, $P$ and $V$ on the rank vector $\br$ of an arbitrary arrangement $\cU_1,\ldots,\cU_{20}$. We write the subspaces by their names in Table~\ref{tab:labels}; on an arbitrary arrangement the names only stand for $\cU_1,\ldots,\cU_{20}$. Let
\begin{align*}
D=\dim\cE_0,\qquad S=\dim\cS^{(0)},\qquad P=\dim\cP^{(0)},\qquad V=v_{\times}+v_{\Sm}+v_{\cS}+v_{\cP}+v_{\cap},
\end{align*}
where the five terms follow Table~\ref{tab:measure}:
\begin{align}
v_{\times}&=\dim(\cG_{02}(\Sm\T)+\cG_{02}(\T^2\Sm))-\dim\cG_{02}(\T^2\Sm), \label{eq:rx}\\
v_{\Sm}&=\dim\cS^{(0)}-\dim\big(\cG_{01}(\Sm)\cap(\cS^{(0)}+\cS^{(1)})\big), \label{eq:rM}\\
v_{\cS}&=\dim\cS^{(0)}-\dim(\cS^{(0)}\cap\cP^{(0)}), \label{eq:rS}\\
v_{\cP}&=\dim\cP^{(0)}-\dim\big(\cG_{02}(\T^2)\cap(\cP^{(0)}+\cP^{(2)})\big), \label{eq:rP}\\
v_{\cap}&=\dim\big(\cG_{01}(\T)\cap(\cP^{(0)}+\cP^{(1)})\big). \label{eq:rcap}
\end{align}
Since $\dim(\cX\cap\cY)=\dim\cX+\dim\cY-\dim(\cX+\cY)$~\cite[2.43]{Axler_LADR}, each of these is a fixed linear combination of the rank coordinates $r(\cA)=\dim\sum_{n\in\cA}\cU_n$. For example, with the indices of Table~\ref{tab:labels} ($\cG_{01}(\Sm)=\cU_7$, $\cS^{(0)}=\cU_8$, $\cS^{(1)}=\cU_{18}$),
\begin{align*}
v_{\Sm}=r(\{8\})-r(\{7\})-r(\{8,18\})+r(\{7,8,18\}).
\end{align*}
We use the same symbols as in Section~\ref{sec:matrix} because, on the encoding of a configuration, these functions equal the values of $D,S,P,V$ for that configuration:
\begin{itemize}[itemsep=1pt]
\item $D$, $S$ and $P$: $\cE_0$ is a copy of $\F^D$, and $\cS^{(0)},\cP^{(0)}$ are $\cS,\cP$ placed on axis $0$.
\item \eqref{eq:rx}: by \eqref{eq:measure1}, the difference of the two dimensions is $\rank(\Sm\T-\T^2\Sm)$.
\item \eqref{eq:rM}: by \eqref{eq:measure}, the intersection consists of the vectors $\bx^{(0)}+(-\Sm\bx)^{(1)}$ with $\bx\in\cS$ and $\Sm\bx\in\cS$, so its dimension is $\dim\{\bx\in\cS:\Sm\bx\in\cS\}$.
\item \eqref{eq:rS}: $\dim(\cS^{(0)}\cap\cP^{(0)})=\dim(\cS\cap\cP)$.
\item \eqref{eq:rP}: by \eqref{eq:measure}, the intersection has dimension $\dim\{\bx\in\cP:\T^2\bx\in\cP\}$.
\item \eqref{eq:rcap}: by \eqref{eq:measure}, the intersection has dimension $\dim\{\bx\in\cP:\T\bx\in\cP\}$, and the image of this subspace under the invertible $\T$ is $\cP\cap\T\cP$.
\end{itemize}

\begin{example}[Encoding of the cycle of length $9$]\label{ex:enc9}
For the configuration of Example~\ref{ex:nine}, the encoding consists of subspaces of $(\F^9)^3$. Write $\boldsymbol e_i^{(k)}$ for $\boldsymbol e_i$ placed on axis $k$, with $i$ modulo $9$. The nine inputs are
\begin{align*}
&\cE_k=\mathrm{span}\{\boldsymbol e_i^{(k)}\},\qquad
\cH_{01}=\mathrm{span}\{\boldsymbol e_i^{(0)}-\boldsymbol e_i^{(1)}\},\qquad
\cH_{12}=\mathrm{span}\{\boldsymbol e_i^{(1)}-\boldsymbol e_i^{(2)}\},\\
&\cG_{01}(\T)=\mathrm{span}\{\boldsymbol e_i^{(0)}-\boldsymbol e_{i+5}^{(1)}\},\qquad
\cG_{01}(\Sm)=\mathrm{span}\{\boldsymbol e_i^{(0)}-\boldsymbol e_{2i}^{(1)}\},\\
&\cS^{(0)}=\mathrm{span}\{\boldsymbol e_3^{(0)},\boldsymbol e_6^{(0)}\},\qquad
\cP^{(0)}=\mathrm{span}\{\boldsymbol e_3^{(0)},\boldsymbol e_4^{(0)},\boldsymbol e_5^{(0)},\boldsymbol e_6^{(0)}\},
\end{align*}
where $i$ ranges over $0,\ldots,8$. The spanning vectors of $\cG_{01}(\T)$ and $\cG_{01}(\Sm)$ store $\T\boldsymbol e_i=\boldsymbol e_{i+5}$ and $\Sm\boldsymbol e_i=\boldsymbol e_{2i}$. The gate outputs follow Table~\ref{tab:labels}; for example, $\cG_{02}(\T^2)=\mathrm{span}\{\boldsymbol e_i^{(0)}-\boldsymbol e_{i+1}^{(2)}\}$ and $\cP^{(2)}=\mathrm{span}\{\boldsymbol e_3^{(2)},\ldots,\boldsymbol e_6^{(2)}\}$. The term $v_{\cP}$ counts the parity dimensions that $\T^2$ sends outside $\cP$. The intersection $\cG_{02}(\T^2)\cap(\cP^{(0)}+\cP^{(2)})$ is spanned by $\boldsymbol e_i^{(0)}-\boldsymbol e_{i+1}^{(2)}$ for $i=3,4,5$: of the four spanning vectors of $\cG_{02}(\T^2)$ that start in $\cP^{(0)}$, the last one, $\boldsymbol e_6^{(0)}-\boldsymbol e_7^{(2)}$, ends outside $\cP^{(2)}$. Hence $v_{\cP}=4-3=1$, and the lost dimension is the position $6$, which $\T^2$ sends to $7$. The same kind of intersection gives $v_{\Sm}=0$ (from $\boldsymbol e_3^{(0)}-\boldsymbol e_6^{(1)}$ and $\boldsymbol e_6^{(0)}-\boldsymbol e_3^{(1)}$ in $\cG_{01}(\Sm)$) and $v_{\cap}=0$, and $v_{\times}=v_{\cS}=0$, so $V=1$, as in Example~\ref{ex:nine}.
\end{example}

\subsection{Recognizing encodings through the penalty \texorpdfstring{$\Delta$}{Delta}}\label{sec:penalties}

The violation $V$ measures how far a configuration is from satisfying the five conditions. The penalty $\Delta$ of this subsection measures something different: whether an arrangement of $20$ subspaces encodes a configuration in the first place. For example, the cycle encodings have $\Delta=0$ and $V=1$. An arbitrary arrangement need not be the encoding of any configuration, and then $D,S,P,V$ need not describe one. Penalties detect this: they are linear functions of the rank vector that are nonnegative and vanish exactly when the subspaces have their intended form. The input penalty checks the inputs, which fix the common coordinates in which the gates work (independent axes, inputs in their planes, graphs of invertible maps), and the gate penalties check that each gate output is the intersection it should be. Thus $\Delta$ checks only this format, which places no constraint on the configuration, while the five conditions are measured by $V$ and never required. Section~\ref{sec:closed} relies on this division of roles.

For axes $i\ne j$, call $\cE_i+\cE_j$ their \emph{plane}. In the input penalty below, $\Gamma$ ranges over the four input graphs $\cH_{01}$, $\cH_{12}$, $\cG_{01}(\T)$ and $\cG_{01}(\Sm)$, and $(i,j)$ denotes its pair of axes: $(0,1)$ for $\cH_{01}$, $\cG_{01}(\T)$ and $\cG_{01}(\Sm)$, and $(1,2)$ for $\cH_{12}$. The \emph{input penalty} is the sum of the following terms:
\begin{itemize}[itemsep=1pt]
\item \emph{Directness:} $\dim\cE_0+\dim\cE_1+\dim\cE_2-\dim(\cE_0+\cE_1+\cE_2)$.
\item \emph{Containment:} $\dim(\cX+\cE_0)-\dim\cE_0$ for $\cX=\cS^{(0)}$ and for $\cX=\cP^{(0)}$, and $\dim(\Gamma+\cE_i+\cE_j)-\dim(\cE_i+\cE_j)$.
\item \emph{Nullspace terms:} $\dim(\Gamma\cap\cE_i)$ and $\dim(\Gamma\cap\cE_j)$.
\item \emph{Image terms:} $\dim(\cE_i+\cE_j+\Gamma)-\dim(\Gamma+\cE_i)$ and $\dim(\cE_i+\cE_j+\Gamma)-\dim(\Gamma+\cE_j)$.
\end{itemize}
All input terms are written with the indices $n$ of Table~\ref{tab:labels}, so each appears once for each index, even when two subspaces coincide; for example, the two containment terms for $\cS^{(0)}$ and $\cP^{(0)}$ are $\sum_{n\in\{8,9\}}\big[r(\{1,n\})-r(\{1\})\big]$. Each term is nonnegative. When $\cE_i\cap\cE_j=\{\boldsymbol 0\}$ and $\Gamma\subseteq\cE_i+\cE_j$, let $\pi_i$ be the projection of $\cE_i\oplus\cE_j$ onto $\cE_i$ along $\cE_j$. Then
\begin{align}
\dim\nul(\pi_i|_{\Gamma})=\dim(\Gamma\cap\cE_j),\qquad \dim\cE_i-\dim\pi_i(\Gamma)=\dim(\cE_i+\cE_j)-\dim(\Gamma+\cE_j), \label{eq:kercoker}
\end{align}
since $\pi_i(\Gamma)+\cE_j=\Gamma+\cE_j$ and $\pi_i(\Gamma)\cap\cE_j=\{\boldsymbol 0\}$. Thus the nullspace terms are the dimensions of the nullspaces of the projections of $\Gamma$ onto its axes, and the image terms are the numbers of dimensions of the axes that the projections miss.

For a gate whose intended output is $\cX\cap\cY$, with $\cX,\cY$ sums of subspaces of the arrangement and proposed output $\cZ$, let
\begin{align*}
\theta_{\cX}&=\dim\cZ-\dim(\cZ\cap\cX)=\dim(\cZ+\cX)-\dim\cX,\\
\theta_{\cY}&=\dim\cZ-\dim(\cZ\cap\cY)=\dim(\cZ+\cY)-\dim\cY,
\end{align*}
the numbers of dimensions of $\cZ$ outside $\cX$ and outside $\cY$. The \emph{gate penalty} is
\begin{align}
2(\theta_{\cX}+\theta_{\cY})+\dim(\cX\cap\cY)-\dim\cZ. \label{eq:gate}
\end{align}
The \emph{subspace distance}~\cite[Section~III-A, eq.~(3)]{Koetter_Kschischang}
\begin{align*}
\dd(\cX,\cY)=\dim(\cX+\cY)-\dim(\cX\cap\cY)
\end{align*}
measures how far a gate output is from its intended value.

\begin{lemma}[Gate penalty]\label{lem:gate}
The penalty \eqref{eq:gate} is at least $\dd(\cZ,\cX\cap\cY)$. Hence it is nonnegative, and it is $0$ exactly when $\cZ=\cX\cap\cY$.
\end{lemma}

\begin{proof}
Intersecting $\cZ\cap\cX$ and $\cZ\cap\cY$ inside $\cZ$,
\begin{align*}
\dim(\cZ\cap\cX\cap\cY)\ge\dim(\cZ\cap\cX)+\dim(\cZ\cap\cY)-\dim\cZ=\dim\cZ-\theta_{\cX}-\theta_{\cY},
\end{align*}
so at most $\theta_{\cX}+\theta_{\cY}$ dimensions of $\cZ$ lie outside $\cX\cap\cY$. In the distance, $\dim(\cZ\cap\cX\cap\cY)$ enters with coefficient $2$, so each dimension of $\cZ$ lost outside $\cX\cap\cY$ is counted twice:
\begin{align*}
\dd(\cZ,\cX\cap\cY)=\dim\cZ+\dim(\cX\cap\cY)-2\dim(\cZ\cap\cX\cap\cY)\le\dim(\cX\cap\cY)-\dim\cZ+2(\theta_{\cX}+\theta_{\cY}),
\end{align*}
and the right side is \eqref{eq:gate}. If $\cZ=\cX\cap\cY$, then $\theta_{\cX}=\theta_{\cY}=0$ and \eqref{eq:gate} equals $\dim(\cX\cap\cY)-\dim\cZ=0$.
\end{proof}

Let the \emph{penalty} $\Delta$ be the sum of the input penalty and the $11$ gate penalties. Like $D$, $S$, $P$ and $V$, it is a fixed linear combination of the rank coordinates: every term is the dimension of a sum of subspaces of the arrangement or, as for $\dim(\Gamma\cap\cE_i)$ and $\dim(\cX\cap\cY)$, a combination of such dimensions; for example, the directness term is $r(\{1\})+r(\{2\})+r(\{3\})-r(\{1,2,3\})$. The next lemma is the result of this section: $D$, $S$, $P$ and $V$ of a configuration are linear functions of the rank vector of its encoding, and $\Delta$ recognizes encodings among all arrangements.

\begin{lemma}[Encoding]\label{lem:encoding}
\begin{enumerate}[label=(\alph*),itemsep=1pt]
\item On the encoding of a configuration, the linear functions $D$, $S$, $P$ and $V$ equal the dimension of its space $\F^D$, its seed dimension, parity dimension and violation \eqref{eq:V}, and the five terms \eqref{eq:rx}--\eqref{eq:rcap} equal the five terms of its violation.
\item On every rank vector of $20$ subspaces, $\Delta\ge0$.
\item An arrangement of $20$ subspaces has $\Delta=0$ if and only if it is the encoding of a configuration.
\end{enumerate}
\end{lemma}

\begin{proof}
\emph{(a) Values on encodings.} Shown in Section~\ref{sec:labels}, after \eqref{eq:rcap}.

\emph{(b) Nonnegativity.} The input terms are nonnegative, and so are the gate penalties by Lemma~\ref{lem:gate}.

\emph{(c) Encodings have $\Delta=0$.} On the encoding of a configuration, the axes are independent, $\cS^{(0)},\cP^{(0)}\subseteq\cE_0$, and each $\Gamma$ lies in its plane. For an invertible matrix $\A$, both projections $(\bx,-\A\bx)\mapsto\bx$ and $(\bx,-\A\bx)\mapsto-\A\bx$ of $\cG_{ij}(\A)$ are invertible, and $\I$, $\T$ and $\Sm$ are invertible. By \eqref{eq:kercoker}, all nullspace and image terms vanish. Every gate output is the intersection of its parents by Lemma~\ref{lem:identities}, so all gate penalties are $0$ by Lemma~\ref{lem:gate}.

\emph{(c) Converse.} Let $\Delta=0$. By (b), every input term and every gate penalty is nonnegative, so each is $0$. The directness term gives $\cE_0\oplus\cE_1\oplus\cE_2$, and the containment terms give $\cS^{(0)},\cP^{(0)}\subseteq\cE_0$ and each $\Gamma$ in its plane. By \eqref{eq:kercoker}, each $\Gamma$ is the graph of an invertible map between its axes: $\boldsymbol\psi_{01}:\cE_0\to\cE_1$ for $\cH_{01}$, $\boldsymbol\psi_{12}:\cE_1\to\cE_2$ for $\cH_{12}$, and two maps $\cE_0\to\cE_1$ for the other two input graphs. Identify $\cE_0$ with $\F^D$, give the vector $\boldsymbol\psi_{01}(\bx)\in\cE_1$ the coordinates $-\bx$, and then give $\boldsymbol\psi_{12}(\boldsymbol y)\in\cE_2$ the coordinates $-\boldsymbol y'$, where $\boldsymbol y'$ are the coordinates of $\boldsymbol y\in\cE_1$. In these coordinates $\cH_{01}=\cG_{01}(\I)$ and $\cH_{12}=\cG_{12}(\I)$, the other two input graphs are $\cG_{01}(\T)$ and $\cG_{01}(\Sm)$ for unique invertible matrices $\T,\Sm$, and $\cS^{(0)},\cP^{(0)}$ define subspaces $\cS,\cP\subseteq\F^D$. Every gate penalty is $0$, so by Lemma~\ref{lem:gate} every gate output is the intersection of its parents, and by Lemma~\ref{lem:identities}, in the order of Table~\ref{tab:labels}, it equals its intended value. In particular, every gate output lies in $\cE_0+\cE_1+\cE_2$, by induction in the same order, since its parents do; so the three axes span the whole arrangement and no part of it lies outside $(\F^D)^3$. Thus the arrangement is the encoding of $(\F^D;\T,\Sm;\cS,\cP)$.
\end{proof}

\section{Rounding and the Linear Rank Inequalities}\label{sec:closed}

Section~\ref{sec:circuit} gives a linear rank inequality on encodings: by Lemma~\ref{lem:encoding}, Lemma~\ref{lem:chain} holds at every rank vector with $\Delta=0$. We round an arbitrary arrangement to an encoding at a cost proportional to $\Delta$ (Section~\ref{sec:repair}), and then use the rounding to obtain inequalities on the whole linear rank cone (Section~\ref{sec:core}).

\subsection{Rounding an arrangement}\label{sec:repair}

Recall the subspace distance of Section~\ref{sec:penalties}, $\dd(\cX,\cY)=\dim(\cX+\cY)-\dim(\cX\cap\cY)$, the number of dimensions in $\cX+\cY$ outside $\cX\cap\cY$. In particular, removing or adding dimensions moves a subspace by a distance equal to their number. The rounding uses two properties of $\dd$.

\begin{lemma}[Subspace distance]\label{lem:dist}
For subspaces of a common space:
\begin{enumerate}[label=(\roman*),itemsep=1pt]
\item $\dd$ is a metric~\cite[Lemma~1]{Koetter_Kschischang}, and $|\dim\cX-\dim\cY|\le\dd(\cX,\cY)$;
\item $\dd(\cX+\cX',\cY+\cY')\le\dd(\cX,\cY)+\dd(\cX',\cY')$ and $\dd(\cX\cap\cX',\cY\cap\cY')\le\dd(\cX,\cY)+\dd(\cX',\cY')$.
\end{enumerate}
\end{lemma}

\begin{proof}
\emph{(i).} Since $\dd(\cX,\cY)=2\dim(\cX+\cY)-\dim\cX-\dim\cY$, the triangle inequality $\dd(\cX,\cZ)\le\dd(\cX,\cY)+\dd(\cY,\cZ)$ is equivalent to $\dim(\cX+\cZ)+\dim\cY\le\dim(\cX+\cY)+\dim(\cY+\cZ)$. This holds since $(\cX+\cY)\cap(\cY+\cZ)\supseteq\cY$ and $(\cX+\cY)+(\cY+\cZ)\supseteq\cX+\cZ$. Also $\dd(\cX,\cY)\ge\dim(\cX+\cY)-\dim\cY\ge\dim\cX-\dim\cY$, and symmetrically.

\emph{(ii).} First let $\cY\subseteq\cX$, so that $\dd(\cX,\cY)=\dim\cX-\dim\cY$, and fix $\cZ$. Subtracting $\dim(\cY+\cZ)+\dim(\cY\cap\cZ)=\dim\cY+\dim\cZ$ from $\dim(\cX+\cZ)+\dim(\cX\cap\cZ)=\dim\cX+\dim\cZ$ gives
\begin{align*}
\big[\dim(\cX+\cZ)-\dim(\cY+\cZ)\big]+\big[\dim(\cX\cap\cZ)-\dim(\cY\cap\cZ)\big]=\dim\cX-\dim\cY.
\end{align*}
Both brackets are nonnegative, since $\cY+\cZ\subseteq\cX+\cZ$ and $\cY\cap\cZ\subseteq\cX\cap\cZ$, so each is at most $\dd(\cX,\cY)$:
\begin{align*}
\dd(\cX+\cZ,\cY+\cZ)\le\dd(\cX,\cY),\qquad \dd(\cX\cap\cZ,\cY\cap\cZ)\le\dd(\cX,\cY).
\end{align*}
For arbitrary $\cX,\cY$, $\dd(\cX,\cY)=\dd(\cX,\cX\cap\cY)+\dd(\cX\cap\cY,\cY)$, and both pairs are nested; by (i) and the nested case, $\dd(\cX+\cZ,\cY+\cZ)\le\dd(\cX,\cY)$ and $\dd(\cX\cap\cZ,\cY\cap\cZ)\le\dd(\cX,\cY)$. Finally, by (i), $\dd(\cX+\cX',\cY+\cY')\le\dd(\cX+\cX',\cY+\cX')+\dd(\cY+\cX',\cY+\cY')\le\dd(\cX,\cY)+\dd(\cX',\cY')$, and the same with intersections.
\end{proof}

Two consequences are used below. First, a rank coordinate $\dim\sum_{n\in\cA}\cU_n$ moves by at most $\sum_{n\in\cA}\dd(\cU_n,\cU_n')$ when each $\cU_n$ is replaced by $\cU_n'$, by (i) and (ii); so if every one of the $20$ subspaces moves by distance at most $\rho\Delta$, for some constant $\rho$, every rank coordinate moves by at most $20\rho\Delta$. Second, replacing $\cZ$ by a subspace $\cZ'\subseteq\cZ$ loses at most $\dim\cZ-\dim\cZ'$ dimensions of $\cX\cap\cZ$: by the nested case in the proof of (ii),
\begin{align}
\dim(\cX\cap\cZ)-\dim(\cX\cap\cZ')=\dd(\cX\cap\cZ,\cX\cap\cZ')\le\dd(\cZ,\cZ')=\dim\cZ-\dim\cZ'. \label{eq:shrink}
\end{align}

We say that an arrangement is \emph{rounded} to an encoding when each of its subspaces is moved, in the distance $\dd$, to the corresponding subspace of an encoding. The rounding fixes only the format of the encoding, while Lemma~\ref{lem:chain} already allows the five conditions to fail (Remark~\ref{rem:cheap}); this is why elementary dimension estimates suffice.

\begin{lemma}[Rounding]\label{lem:repair}
There is an absolute constant $\rho$ such that every arrangement of $20$ subspaces can be changed to one with $\Delta=0$ by moving each subspace by distance at most $\rho\Delta$.
\end{lemma}

\begin{proof}
Every penalty term of the original arrangement is at most $\Delta$, the value of the penalty for the original arrangement, which stays fixed throughout the proof. We write $O(\Delta)$ for a quantity whose absolute value is at most an absolute constant times $\Delta$. As in Section~\ref{sec:penalties}, $\Gamma$ ranges over $\cH_{01},\cH_{12},\cG_{01}(\T),\cG_{01}(\Sm)$, with axes $(i,j)$.

We use one observation throughout. Each input term is a combination, with coefficients $\pm1$, of at most four rank coordinates, each the dimension of a sum of at most three inputs. If every input moves by $O(\Delta)$, each of these rank coordinates moves by $O(\Delta)$ by Lemma~\ref{lem:dist}, so each input term changes by $O(\Delta)$ and remains $O(\Delta)$.

\emph{Step 1: Independent axes of equal dimension.} Keep $\cE_0$, replace $\cE_1$ by a complement of $\cE_1\cap\cE_0$ in $\cE_1$, and replace $\cE_2$ by a complement of $\cE_2\cap(\cE_0+\cE_1)$ in $\cE_2$. These replacements do not change $\cE_0+\cE_1$ or $\cE_0+\cE_1+\cE_2$, and they make the sum direct, so the total number of dimensions removed is the directness term, at most $\Delta$, so each plane loses at most $\Delta$ dimensions. Replace each $\Gamma$ by its intersection with its new plane, and $\cS^{(0)},\cP^{(0)}$ by their intersections with $\cE_0$; each moves by at most $2\Delta$: its containment term pays for intersecting with the original plane or axis, and \eqref{eq:shrink} for the loss of at most $\Delta$ dimensions of that plane or axis. Now the axes are independent, every other input lies in its axis or plane, and by the observation every input term is $O(\Delta)$. By \eqref{eq:kercoker}, the nullspace terms are the dimensions of the nullspaces of the projections $\pi_i|_\Gamma$, and the image terms are the numbers of dimensions of the axes that the projections miss, so both are $O(\Delta)$. Since
\begin{align*}
\dim\cE_i=\dim\Gamma-\dim\nul(\pi_i|_\Gamma)+\big(\dim\cE_i-\dim\pi_i(\Gamma)\big),
\end{align*}
$\dim\cE_i=\dim\Gamma+O(\Delta)$, and in the same way $\dim\cE_j=\dim\Gamma+O(\Delta)$. Applied to $\cH_{01}$ and $\cH_{12}$, this shows that the three axes have dimensions within $O(\Delta)$ of each other. Shrink each axis to a subspace of the smallest dimension $D'$, removing $O(\Delta)$ dimensions, and intersect the other inputs again with their new axes and planes, moving them by $O(\Delta)$ by \eqref{eq:shrink}. By the observation, every input term is still $O(\Delta)$, and the directness and containment terms are $0$.

\emph{Step 2: Complete the graphs.} In each $\Gamma$, the nullspaces $\Gamma\cap\cE_j$ and $\Gamma\cap\cE_i$ of the two projections meet only in $\{\boldsymbol 0\}$ and have $O(\Delta)$ dimensions; replace $\Gamma$ by a complement of their sum in $\Gamma$, deleting $O(\Delta)$ dimensions. Both projections of the new $\Gamma$ have nullspace $\{\boldsymbol 0\}$, so it is the graph of an invertible map $\boldsymbol\psi$ between a subspace of $\cE_i$ and a subspace of $\cE_j$ of the same dimension, each missing $O(\Delta)$ dimensions of its axis. Since both axes have dimension $D'$, complements of these two subspaces in their axes have equal dimension; extend $\boldsymbol\psi$ by any invertible map between the complements and replace $\Gamma$ by the graph of the extended map $\cE_i\to\cE_j$, adding $O(\Delta)$ dimensions. Now every input term is $0$, and every input has moved by distance at most $\rho_0\Delta$ for an absolute constant $\rho_0$.

\emph{Step 3: Recompute the gates.} By Table~\ref{tab:labels}, every gate output has depth at most $5$. In the order of Table~\ref{tab:labels}, replace each gate output $\cZ$ with parents $\cX,\cY$ by $\cZ^\ast=\cX^\ast\cap\cY^\ast$, where $\cX^\ast,\cY^\ast$ are the parents formed from the rounded subspaces. By Lemma~\ref{lem:gate} and Lemma~\ref{lem:dist},
\begin{align*}
\dd(\cZ,\cZ^\ast)\le\dd(\cZ,\cX\cap\cY)+\dd(\cX\cap\cY,\cX^\ast\cap\cY^\ast)\le\Delta+\dd(\cX,\cX^\ast)+\dd(\cY,\cY^\ast).
\end{align*}
Each parent is a sum of at most two subspaces, so if every subspace of depth at most $h-1$ has moved by at most $\rho_{h-1}\Delta$, every gate output of depth $h$ moves by at most $\rho_h\Delta$ with $\rho_h=1+4\rho_{h-1}$. Hence every subspace moves by at most $\rho\Delta$ with $\rho=\rho_5$, an absolute constant. Every gate penalty is now $0$ by Lemma~\ref{lem:gate}, and the input terms do not involve gate outputs, so the rounded arrangement has penalty zero.
\end{proof}

Together with Lemma~\ref{lem:encoding}(c), Lemma~\ref{lem:repair} says that every arrangement of $20$ subspaces lies, subspace by subspace, within distance $\rho\Delta$ of the encoding of some configuration over the same field. So any linear inequality that holds on encodings holds on every arrangement up to a multiple of $\Delta$; Section~\ref{sec:core} makes this precise.

\subsection{The linear rank inequalities}\label{sec:core}

This subsection combines the three ingredients into the conversion of Lemma~\ref{lem:chain}, the main result of Sections~\ref{sec:graphs}--\ref{sec:closed}.

\begin{theorem}[Linear rank inequalities]\label{prop:valid}
There are absolute constants $b_L$, for integers $L\ge0$, and $b$, independent of the fields and the dimension, such that for every nonempty collection $\Phi$ of fields, on $\cC_{20}(\Phi)$,
\begin{align*}
D/2^L+LV-S+b_L\Delta\ge0\quad\mbox{for every integer } L\ge0,\qquad V+b\Delta\ge0.\tag{\ref{eq:valid}}
\end{align*}
\end{theorem}

\begin{proof}
\emph{Rounding a linear inequality.} For a linear function $f=\sum_{\cA}f_{\cA}\,r(\cA)$ of the rank vector, as in Section~\ref{sec:problem}, let $\|f\|_1=\sum_{\cA}|f_{\cA}|$. Let $\br$ be the rank vector of an arrangement over a field in $\Phi$, and let $\br^\ast$ be the rank vector of the arrangement given by Lemma~\ref{lem:repair}, which has $\Delta=0$ and lies over the same field. Every rank coordinate moves by at most $20\rho\Delta(\br)$, so
\begin{align}
|f(\br)-f(\br^\ast)|\le20\rho\|f\|_1\Delta(\br). \label{eq:fmove}
\end{align}
If $f\ge0$ at every rank vector over a field in $\Phi$ with $\Delta=0$, then $f(\br)\ge f(\br^\ast)-20\rho\|f\|_1\Delta(\br)\ge-20\rho\|f\|_1\Delta(\br)$. This inequality is linear and homogeneous, so it holds for conic combinations, also of rank vectors over different fields in $\Phi$, and by continuity on the closure:
\begin{align}
f\ge0\ \mbox{at every rank vector over a field in $\Phi$ with }\Delta=0\quad\Longrightarrow\quad f+20\rho\|f\|_1\Delta\ge0\ \mbox{on }\cC_{20}(\Phi). \label{eq:general}
\end{align}

\emph{Encodings.} Let $\br^\ast$ be the rank vector of an arrangement with $\Delta=0$. By Lemma~\ref{lem:encoding}(c), the arrangement is the encoding of a configuration, and by Lemma~\ref{lem:encoding}(a) the values of $D,S,P,V$ at $\br^\ast$ equal the values of $D,S,P,V$ for that configuration. Lemma~\ref{lem:chain} gives the first inequality below, and the second holds because a violation is a sum of nonnegative terms:
\begin{align}
D/2^L+LV-S\ge0\qquad\mbox{and}\qquad V\ge0\qquad\mbox{at }\br^\ast. \label{eq:exactineq}
\end{align}

\emph{Conclusion.} Applying \eqref{eq:general} to the two functions in \eqref{eq:exactineq} gives \eqref{eq:valid} with
\begin{align*}
b_L=20\rho\,\|D/2^L+LV-S\|_1,\qquad b=20\rho\,\|V\|_1,
\end{align*}
which depend only on the formulas of Section~\ref{sec:labels} and not on the fields.
\end{proof}

\begin{remark}[Why the conversion costs only $b_L\Delta$]\label{rem:cheap}
Theorem~\ref{prop:valid} removes the restriction $\Delta=0$ from an inequality proved on encodings, at the cost of $b_L\Delta$, uniformly over fields and dimensions. Three features of the design make this possible.
\begin{itemize}[itemsep=1pt]
\item \emph{Format versus conditions.} The penalty $\Delta$ checks only that an arrangement is the encoding of some configuration, and every two invertible matrices and every two subspaces form a configuration. The five conditions are never required: $V$ measures them, and Lemma~\ref{lem:chain} tolerates their failure. So rounding never has to make the five conditions hold.
\item \emph{Input terms are dimension counts.} Each input term counts the dimensions by which some subspaces miss their intended form, for example the nullspace of a projection or the part of an axis that a projection misses. Rounding deletes or adds at most a constant multiple of that many dimensions (Steps~1 and~2 of the proof of Lemma~\ref{lem:repair}), over every field.
\item \emph{An acyclic construction of fixed size.} Each gate output is the intersection of its two parents, which are sums of earlier subspaces. By Lemma~\ref{lem:dist}, a sum or an intersection moves by at most the total distance moved by the subspaces it is formed from. So errors grow by a fixed factor at each level of depth, and the depth is at most $5$ (Step~3 of the proof of Lemma~\ref{lem:repair}).
\end{itemize}
\end{remark}

\section{\texorpdfstring{Proof of Theorem~\ref{thm:main} and Its Corollaries}{Proof of Theorem 1 and Its Corollaries}}\label{sec:proofs}

This section puts the two parts of Figure~\ref{fig:structure} together: Theorem~\ref{prop:valid} from the bound and the encodings of the cycle configurations from the construction. Section~\ref{sec:proof-main} proves Theorem~\ref{thm:main}. The same two parts give Corollary~\ref{prop:nonattained} in Section~\ref{sec:nonattained}, where the parity bound replaces the chain inequalities, and Corollaries~\ref{cor:boundary} and~\ref{cor:semialg} in Section~\ref{sec:proof-cor}, where the cycles of different lengths are compared at a fixed violation.

We work at $N=20$ throughout this section. For $N>20$, keeping the coordinates indexed by subsets of $\{1,\ldots,20\}$ maps $\cC_N(\Phi)$ to all of $\cC_{20}(\Phi)$, and padding with $N-20$ zero subspaces maps back without changing those coordinates. So finite generation and semialgebraicity~\cite[Theorem~2.2.1]{BCR} would pass from $N$ to $20$, and a point of $\cC_{20}(\Phi)$ outside the conic hull of rank vectors, once padded, stays outside the conic hull for $N$ subspaces.

\subsection{The linear rank cone is not polyhedral}\label{sec:proof-main}

The proof works on the face $\cC_{\Delta}=\cC_{20}(\Phi)\cap\{\Delta=0\}$, which contains all encodings. It is a face of $\cC_{20}(\Phi)$: by Lemma~\ref{lem:encoding}(b), $\Delta\ge0$ at every rank vector of $20$ subspaces, and since $\Delta$ is linear, also on conic combinations and, by continuity, on $\cC_{20}(\Phi)$. The proof has three steps. First, Lemma~\ref{lem:zero} shows that $V\ge0$ on $\cC_{\Delta}$ and that $V=0$ forces $S=0$ there. Second, if the cone is finitely generated, so is $\cC_{\Delta}$, and Lemma~\ref{lem:ratio}, a general fact about finitely generated cones, then gives $S\le cV$ on $\cC_{\Delta}$. Third, the cycle encodings contradict this bound.

\begin{lemma}[Zero violation on the face $\Delta=0$]\label{lem:zero}
For every nonempty collection $\Phi$ of fields, $V\ge0$ on $\cC_{\Delta}$, and every point of $\cC_{\Delta}$ with $V=0$ has $S=0$.
\end{lemma}

\begin{proof}
On $\cC_{\Delta}$, $\Delta=0$, so $V=V+b\Delta\ge0$ by Theorem~\ref{prop:valid}. If also $V=0$, then \eqref{eq:valid} gives $S\le D/2^L$ for every integer $L\ge0$, and $S\ge0$ because $S$ is nonnegative at every rank vector, so $S=0$.
\end{proof}

The second step is a general fact about finitely generated cones.

\begin{lemma}[Proportional bound under finite generation]\label{lem:ratio}
Let $\cC$ be a finitely generated cone, and let $f,g$ be linear functions with $g\ge0$ on $\cC$, such that every point of $\cC$ with $g=0$ has $f\le0$. Then there is a constant $c\ge0$ such that $f\le cg$ on $\cC$.
\end{lemma}

\begin{proof}
Let finitely many vectors $\boldsymbol w_i$ generate $\cC$, and let $c$ be the largest of $0$ and the ratios $f(\boldsymbol w_i)/g(\boldsymbol w_i)$ over the generators with $g(\boldsymbol w_i)>0$. Then $f(\boldsymbol w_i)\le cg(\boldsymbol w_i)$ for every $i$: by the choice of $c$ if $g(\boldsymbol w_i)>0$, and because $f(\boldsymbol w_i)\le0=cg(\boldsymbol w_i)$ otherwise. Every point $\br=\sum_i\alpha_i\boldsymbol w_i$ with $\alpha_i\ge0$ then satisfies
\begin{align*}
f(\br)=\sum_i\alpha_if(\boldsymbol w_i)\le c\sum_i\alpha_ig(\boldsymbol w_i)=cg(\br).
\end{align*}
\end{proof}

\begin{proof}[Proof of Theorem~\ref{thm:main}]
Suppose, to the contrary, that $\cC_{20}(\Phi)$ is polyhedral, i.e., finitely generated. Then its face $\cC_{\Delta}$ is polyhedral (Section~\ref{sec:problem}). By Lemma~\ref{lem:zero}, Lemma~\ref{lem:ratio} applies with $\cC=\cC_{\Delta}$, $f=S$ and $g=V$, and gives a constant $c$ with $S\le cV$ on $\cC_{\Delta}$.

The rank vectors of the cycle encodings over any field in $\Phi$ lie in $\cC_{20}(\Phi)$ and have $\Delta=0$ by Lemma~\ref{lem:encoding}(c), so they lie in $\cC_{\Delta}$. By Lemma~\ref{lem:encoding}(a), their values of $(D,S,V)$ are those of the cycle configurations, $(3(2^\mu-1),\mu,1)$ by Lemma~\ref{lem:witness}. They have $V=1$ and $S=\mu$, so $\mu\le c$ for every $\mu$, which is impossible. Hence $\cC_{20}(\Phi)$ is not polyhedral.
\end{proof}

\subsection{The conic hull of rank vectors is not closed}\label{sec:nonattained}

The same construction shows that the conic hull of rank vectors is not closed.

\begin{corollary}[Conic hull not closed]\label{prop:nonattained}
For every $N\ge20$ and every nonempty collection $\Phi$ of fields, $\cone\big(\bigcup_{\F\in\Phi}\cR_{N}(\F)\big)$ is not closed.
\end{corollary}

On the slice $\{D=1,\ \Delta=V=0\}$, Lemma~\ref{lem:core} below forces $P=0$ for every finite conic combination of rank vectors. Dividing the cycle rank vectors by the configuration dimensions $D$ gives $D=1$, $\Delta=0$, $V\to0$ and $P\to1/2$.

\begin{lemma}[Parity on conic combinations]\label{lem:core}
For every nonempty collection $\Phi$ of fields, every conic combination of rank vectors of $20$ subspaces over fields in $\Phi$ with $\Delta=V=0$ has $P=0$.
\end{lemma}

\begin{proof}
Let $\br=\sum_i\alpha_i\br_i$ with $\alpha_i>0$ and rank vectors $\br_i$ over fields in $\Phi$, and $\Delta(\br)=V(\br)=0$. By Lemma~\ref{lem:encoding}(b), $\Delta(\br_i)\ge0$ for every $i$, and $\sum_i\alpha_i\Delta(\br_i)=0$, so every $\Delta(\br_i)=0$. Then, by Lemma~\ref{lem:encoding}(c), every $\br_i$ is the rank vector of the encoding of a configuration, and by Lemma~\ref{lem:encoding}(a), $V(\br_i)$ and $P(\br_i)$ are the violation and the parity dimension of that configuration. A violation is a sum of nonnegative terms, so $V(\br_i)\ge0$, and $\sum_i\alpha_iV(\br_i)=0$ gives every $V(\br_i)=0$. By Lemma~\ref{lem:parity}(b), every $P(\br_i)=0$, so $P(\br)=0$.
\end{proof}

\begin{proof}[Proof of Corollary~\ref{prop:nonattained}]
Let $\cC^{\circ}=\cone\big(\bigcup_{\F\in\Phi}\cR_{20}(\F)\big)$, with closure $\cC_{20}(\Phi)$. Fix a field $\F\in\Phi$, and let $\br_\mu$ be the rank vector of the cycle encoding with parameter $\mu$ over $\F$; it has $D=3(2^\mu-1)$, $V=1$, $\Delta=0$ and $P=(D-1)/2$. Every coordinate of $\br_\mu$ is at most $3D$, the dimension of the three axes together, so the vectors $\br_\mu/D\in\cC^{\circ}$ are bounded, and a subsequence converges to a vector $\br_\infty\in\cC_{20}(\Phi)$. By continuity,
\begin{align*}
D(\br_\infty)=1,\qquad\Delta(\br_\infty)=0,\qquad V(\br_\infty)=\lim_\mu \frac{1}{D}=0,\qquad P(\br_\infty)=\lim_\mu \frac{D-1}{2D}=\frac12.
\end{align*}
By Lemma~\ref{lem:core}, $\br_\infty\notin\cC^{\circ}$, so $\cC^{\circ}$ is not closed.
\end{proof}

Applying \eqref{eq:general} to $D+V-2P$, which is nonnegative on encodings by Lemma~\ref{lem:encoding}(a) and Lemma~\ref{lem:parity}(a), gives $P\le1/2$ wherever $D=1$ and $\Delta=V=0$ on $\cC_{20}(\Phi)$, so the limit point $\br_\infty$ achieves the largest possible value of $P$ there.

\subsection{The linear rank cone is not semialgebraic}\label{sec:proof-cor}

The proof of Theorem~\ref{thm:main} also determines the leading term of how large the seed dimension can be at small violation. Let
\begin{align*}
\sigma(\varepsilon)=\sup\big\{S(\br):\ \br\in\cC_{20}(\Phi),\ D(\br)=1,\ \Delta(\br)=0,\ V(\br)\le\varepsilon\big\},
\end{align*}
the largest normalized seed dimension at violation at most $\varepsilon$.

\begin{corollary}[Logarithmic trade-off]\label{cor:boundary}
For every nonempty collection $\Phi$ of fields, as $\varepsilon\to0$,
\begin{align*}
\sigma(\varepsilon)=\varepsilon\log_2\frac1\varepsilon+O(\varepsilon),
\end{align*}
with the constant in $O(\varepsilon)$ independent of $\Phi$.
\end{corollary}

\begin{proof}
We show that for $0<\varepsilon\le1/2$,
\begin{align*}
\varepsilon\log_2\frac1\varepsilon-3\varepsilon\le \sigma(\varepsilon)\le \varepsilon\log_2\frac1\varepsilon+2\varepsilon.
\end{align*}

\emph{Upper bound.} By Theorem~\ref{prop:valid}, every $\br\in\cC_{20}(\Phi)$ with $D=1$ and $\Delta=0$ satisfies $S\le2^{-L}+LV$ for every integer $L\ge0$. Since $0<\varepsilon\le1/2$, there is an integer $L\ge1$ with $1/\varepsilon\le2^L<2/\varepsilon$; then $2^{-L}\le\varepsilon$ and $L<1+\log_2(1/\varepsilon)$. For $V\le\varepsilon$,
\begin{align*}
S\le\varepsilon+\varepsilon\Big(1+\log_2\frac1\varepsilon\Big)=\varepsilon\log_2\frac1\varepsilon+2\varepsilon.
\end{align*}

\emph{Lower bound.} The encoding of $(\F^1;\I,\I;\{\boldsymbol 0\},\{\boldsymbol 0\})$ over a field in $\Phi$ gives a point $\br_0\in\cC_{20}(\Phi)$ with $D=1$ and $\Delta=V=S=0$, so $\sigma(\varepsilon)\ge0$; this proves the lower bound for $\varepsilon>1/3$, where $\log_2(1/\varepsilon)<3$. Let $0<\varepsilon\le1/3$, and choose the longest cycle with $D\le1/\varepsilon$: let $\mu=\lfloor\log_2(1+1/(3\varepsilon))\rfloor\ge1$, so that $D_\mu=3(2^\mu-1)\le1/\varepsilon$. The cycle encoding with parameter $\mu$ has $\Delta=0$ and, by Lemma~\ref{lem:encoding}(a) and Lemma~\ref{lem:witness}, $(D,S,V)=(D_\mu,\mu,1)$; its rank vector divided by $D_\mu$ is a point $\hat{\br}_\mu\in\cC_{20}(\Phi)$ with $D=1$, $\Delta=0$, $V=1/D_\mu$ and $S=\mu/D_\mu$. Let $\br=\varepsilon D_\mu\hat{\br}_\mu+(1-\varepsilon D_\mu)\br_0$, a convex combination since $\varepsilon D_\mu\le1$. Then $\br\in\cC_{20}(\Phi)$, $D(\br)=1$, $\Delta(\br)=0$, $V(\br)=\varepsilon$ and $S(\br)=\mu\varepsilon$. Since $\mu>\log_2(1+1/(3\varepsilon))-1>\log_2(1/\varepsilon)-\log_23-1$,
\begin{align*}
\sigma(\varepsilon)\ge\mu\varepsilon\ge\varepsilon\log_2\frac1\varepsilon-3\varepsilon.
\end{align*}
\end{proof}

A set is \emph{semialgebraic} if it is described by finitely many polynomial equations and inequalities, combined with ``and'', ``or'' and ``not''~\cite{BCR}. Every polyhedral cone is semialgebraic, so the next result implies Theorem~\ref{thm:main}. The reason is the logarithm in Corollary~\ref{cor:boundary}: near $0$, a semialgebraic function of one variable behaves like a power of $\varepsilon$, and $\varepsilon\log_2(1/\varepsilon)$ does not.

\begin{corollary}[Not semialgebraic]\label{cor:semialg}
For every $N\ge20$ and every nonempty collection $\Phi$ of fields, $\cC_N(\Phi)$ is not semialgebraic.
\end{corollary}

\begin{proof}
Suppose that $\cC_{20}(\Phi)$ is semialgebraic. Call $\br\in\cC_{20}(\Phi)$ \emph{feasible} if $D(\br)=1$, $\Delta(\br)=0$ and $V(\br)\le\varepsilon$. Then $s=\sigma(\varepsilon)$ exactly when $S(\br)\le s$ at every feasible $\br$ and, for every $s'<s$, some feasible $\br$ has $S(\br)>s'$. By the Tarski--Seidenberg theorem~\cite[Theorem~2.2.1]{BCR}, a set described from semialgebraic sets by such ``for every'' and ``for some'' conditions on real numbers is again semialgebraic; so the set of pairs $(\varepsilon,\sigma(\varepsilon))$, $0<\varepsilon\le1/2$, is semialgebraic. This set has only one point above each $\varepsilon$, so it has empty interior in the plane, and therefore it is contained in the set where some nonzero polynomial $\chi(\varepsilon,s)=\sum_{i,j}\chi_{ij}\varepsilon^is^j$ vanishes~\cite{BCR}: $\chi(\varepsilon,\sigma(\varepsilon))=0$ for all $0<\varepsilon\le1/2$.

By Corollary~\ref{cor:boundary}, $\sigma(\varepsilon)=\varepsilon\kappa(\varepsilon)$ with $\kappa(\varepsilon)=\log_2(1/\varepsilon)+O(1)$, so, as $\varepsilon\to0$, $\kappa\to\infty$ and $\varepsilon^i\kappa^j\to0$ for every $i\ge1$ and every integer $j$. In $\chi(\varepsilon,\varepsilon\kappa)=\sum_{i,j}\chi_{ij}\varepsilon^{i+j}\kappa^j$, choose the nonzero term with the smallest $i+j$, breaking ties by the largest $j$. The ratio of every other nonzero term to the chosen term tends to $0$ as $\varepsilon\to0$. Thus the sum is the chosen term times $1+o(1)$, so $\chi(\varepsilon,\sigma(\varepsilon))\ne0$ for all sufficiently small $\varepsilon$, a contradiction.
\end{proof}

\section{Discussion}\label{sec:discussion}

The proof of Theorem~\ref{thm:main} uses inequalities indexed by arbitrarily large $L$ while keeping the number of subspaces fixed. The encoding uses $20$ subspaces because it gives each intermediate matrix graph and each needed copy of a subspace its own subspace in the arrangement. This makes each term of the violation a direct expression in the rank coordinates and lets the rounding proof follow the order of the construction. Appendix~\ref{app:eleven} lowers the bound to $11$ subspaces for the closed-cone results and to $10$ for nonclosedness of the conic hull (Theorem~\ref{thm:eleven}). The smallest number of subspaces for which the linear rank cone is not polyhedral remains open. It lies between $6$ and $11$: the cone is polyhedral for $N\le5$~\cite{HRSV,DFZ_five}, also over every fixed field~\cite[Section~4]{DFZ_five}, and not polyhedral for $N\ge11$.

\subsection{The five conditions}\label{sec:disc-conditions}

All five conditions in \eqref{eq:rel} are needed for the zero-seed implication on the linear rank cone. If only one of $\Sm\T=\T^2\Sm$, $\cS\subseteq\cP$, $\T^2\cP\subseteq\cP$ and $\cP\cap\T\cP=\{\boldsymbol 0\}$ fails, $S$ can be a fixed fraction of $D$:
\begin{itemize}[itemsep=1pt]
\item only $\Sm\T=\T^2\Sm$ fails: $D=2$, $\T$ swapping $\boldsymbol e_0,\boldsymbol e_1$, $\Sm=\I$ and $\cS=\cP=\mathrm{span}\{\boldsymbol e_0\}$;
\item only $\cS\subseteq\cP$ fails: $\T=\Sm=\I$, $\cP=\{\boldsymbol 0\}$ and $\cS=\F^D$;
\item only $\T^2\cP\subseteq\cP$ fails: $D=3$, $\T\boldsymbol e_i=\boldsymbol e_{i+1}$, $\Sm\boldsymbol e_i=\boldsymbol e_{-i}$ (indices modulo $3$) and $\cS=\cP=\mathrm{span}\{\boldsymbol e_0\}$;
\item only $\cP\cap\T\cP=\{\boldsymbol 0\}$ fails: $\T=\Sm=\I$ and $\cS=\cP=\F^D$.
\end{itemize} The remaining condition, $\Sm\cS=\cS$, is not needed at exact configurations, since $\Sm\T=\T^2\Sm$, $\T^2\cP\subseteq\cP$ and $\cP\cap\T\cP=\{\boldsymbol 0\}$ force $P=0$ as in Lemma~\ref{lem:parity}(b), and $\cS\subseteq\cP$ then gives $S=0$. It is needed on the linear rank cone: the cycle configurations with $\cS$ replaced by $\cP$ have $v_{\times}=v_{\cS}=v_{\cap}=0$, $v_{\cP}=1$ and $S=(D-1)/2$, so divided by $D$ they have a subsequence that converges to a point where the other four terms vanish and $S=1/2$. The doubling bound controls $S$ as the total violation tends to $0$. The exact implication obtained from the other four conditions alone does not extend to the closed cone.

\subsection{\texorpdfstring{The inequalities \eqref{eq:valid}}{The inequalities (1)}}\label{sec:disc-valid}

The proof of Theorem~\ref{thm:main} uses only that each inequality in \eqref{eq:valid} is a valid linear rank inequality on $20$ subspaces (Theorem~\ref{prop:valid}). Which kind of inequality each member is plays no role.

Infinitely many members are not Shannon type. The cone of vectors satisfying the Shannon inequalities on $20$ variables~\cite{Yeung_book}, intersected with $\{\Delta=0,\ V\ge0\}$, is polyhedral and contains every cycle encoding. Some generator $\boldsymbol w$ of this cone has $\Delta=V=0$ and $S>0$: otherwise Lemma~\ref{lem:ratio} would give $S\le cV$ on the cone, which the cycle encodings violate. At $\boldsymbol w$, \eqref{eq:valid} reduces to $S\le D/2^L$, which fails for every $L$ with $2^L>D(\boldsymbol w)/S(\boldsymbol w)$. The same argument applies to the cone of any finite list of linear rank inequalities, such as the Shannon, Ingleton~\cite{Ingleton} and Dougherty--Freiling--Zeger~\cite{DFZ_five} inequalities. So no finite list of linear rank inequalities implies the whole family \eqref{eq:valid}.

This does not say that the members are facets of the cone. The proof does not identify facets, and the constants $b_L$ are not optimized. It would be interesting to see whether the $b_L$ can be chosen so that infinitely many members of \eqref{eq:valid} define facets of $\cC_{20}(\Phi)$, and which members follow from the Shannon and Ingleton inequalities; by the argument above, only finitely many do.

\subsection{Semialgebraic descriptions}\label{sec:disc-semialg}

Corollary~\ref{cor:semialg}, which implies Theorem~\ref{thm:main}, rules out an exact description of the linear rank cone by finitely many polynomial inequalities, also with finitely many auxiliary real variables, since projections of semialgebraic sets are semialgebraic. In particular, the cone is not the projection of the feasible set of a finite semidefinite program. The cone is thus not merely curved, like a cone with a circular cross-section: on the slice $D=1$, $\Delta=0$, the largest seed dimension at violation at most $\varepsilon$ is $\varepsilon\log_2(1/\varepsilon)+O(\varepsilon)$ (Corollary~\ref{cor:boundary}), which no polynomial relation can produce. Approximations by finitely many linear or semidefinite constraints remain possible.

\subsection{Related work}\label{sec:disc-related}

\emph{Algebra in subspace incidences.} Encodings of algebra in subspace incidences go back to von Staudt's algebra of throws~\cite{vonStaudt}. The closest precedent is the work of K\"uhne, Pendavingh and Yashfe, who use the relation $\Bm\A^2\Bm^{-1}=\A^3$, together with a group word that evaluates to the identity matrix in every finite-dimensional matrix solution, to construct a skew-linear matroid with no multilinear representation~\cite[Section~6]{KPY_vonstaudt}. Here the relation is $\Sm\T\Sm^{-1}=\T^2$, and the doubling turns it, together with the parity subspace, into an inequality, Lemma~\ref{lem:chain}, that holds for every violation, with the additive term $LV$. This quantitative form, rather than an exact identity, is what carries over to the linear rank cone.

\emph{Groups and rank distance.} The condition $\Sm\T=\T^2\Sm$ is the defining relation of the Baumslag--Solitar group $\mathrm{BS}(1,2)$~\cite{BaumslagSolitar}, as the relation of~\cite[Section~6]{KPY_vonstaudt} is that of $\mathrm{BS}(2,3)$. The quantity $v_{\times}/D=\rank(\Sm\T-\T^2\Sm)/D$ is the normalized rank distance between $\Sm\T$ and $\T^2\Sm$, the distance used for linear sofic approximations of groups~\cite[Section~2]{AP_linearsofic}. Here this term, together with the other four terms of the violation, enters linear inequalities in rank coordinates.

\emph{Conditional inequalities.} The two implications used here show the two behaviors that Kaced and Romashchenko study for conditional information inequalities~\cite{KacedRomashchenko}. The implication $\Delta=V=0\Rightarrow S=0$ survives the closure, but admits no uniform linear relaxation $S\le cV$ on $\Delta=0$ (Theorem~\ref{thm:main}). The implication $\Delta=V=0\Rightarrow P=0$ holds on the conic hull of rank vectors and fails on its closure (Corollary~\ref{prop:nonattained}).

\emph{Limits of representations.} K\"uhne and Yashfe announced a rational polymatroid that satisfies all linear rank inequalities but has no representable multiple~\cite{Yashfe_OWR}, and later showed that deciding whether an input matroid is almost multilinearly representable over a specified field is undecidable~\cite{KY_almost}; there the size of the ground set varies with the input, while the results here concern each fixed $N$. If such a polymatroid lies in the linear rank cone over a fixed field and no multiple of it is representable over that field, it shows that the conic hull over that field is not closed, since a rational point of the conic hull is a rescaled rank vector of a direct sum. Corollary~\ref{prop:nonattained} gives an explicit number of subspaces and a construction that works for every nonempty collection of fields.

\emph{Interference alignment.} The cycle configurations also resemble asymptotic interference alignment~\cite{CJ_alignment}. There, a beamforming space is spanned by the images of a vector under monomials in channel-derived matrices, a multivariate analogue of the Krylov subspace $\cK_j$ of Section~\ref{sec:chain}. Separation, $\cP\cap\T\cP=\{\boldsymbol 0\}$, keeps a subspace apart from its image, as alignment keeps the desired signal apart from interference, and Lemma~\ref{lem:parity}(a), $2P\le D+V$, is the counterpart of each user receiving half of the dimensions. In both, a span grows while the conditions fail only at its boundary: the cycle configurations fail in a single dimension, $V=1$, where the cycle closes, while $D$ and $P$ grow.

\appendix
\makeatletter
\renewcommand\@seccntformat[1]{\@ifundefined{appfmt@#1}{\csname the#1\endcsname\quad}{\csname appfmt@#1\endcsname}}
\def\appfmt@section{Appendix~\thesection:\ }
\makeatother
\section{How the Results Depend on Each Other}\label{app:deps}

Table~\ref{tab:deps} lists the results of Sections~\ref{sec:matrix}--\ref{sec:proofs} in order, the role of each in the argument (a part of Figure~\ref{fig:structure}, with the three ingredients of the conversion named as encoding, penalty and rounding, or a corollary), and the earlier results used directly in its proof. The construction needs only Lemma~\ref{lem:witness} and the encoding. The bound needs Lemma~\ref{lem:chain} and the conversion, whose three ingredients are provided by Lemmas~\ref{lem:identities}--\ref{lem:repair} and combined in Theorem~\ref{prop:valid}. In Sections~\ref{sec:matrix}--\ref{sec:proofs}, Lemmas~\ref{lem:parity} and~\ref{lem:core} are used only for Corollary~\ref{prop:nonattained}.

\begin{table}[H]
\centering
\small\setlength{\tabcolsep}{3.5pt}
\begin{tabular}{@{}llll@{}}
\toprule
Result & Section & Role & Uses\\
\midrule
Lemma~\ref{lem:witness} (cycle configurations) & \ref{sec:witness} & construction & --\\
Lemma~\ref{lem:chain} (chain inequalities) & \ref{sec:chain} & bound, step 1 & --\\
Lemma~\ref{lem:parity} (parity bound) & \ref{sec:parity} & Corollary~\ref{prop:nonattained} & --\\
Lemma~\ref{lem:identities} (graph identities) & \ref{sec:graphs} & encoding & --\\
Lemma~\ref{lem:gate} (gate penalty) & \ref{sec:penalties} & penalty & --\\
Lemma~\ref{lem:encoding} (encoding) & \ref{sec:penalties} & encoding, penalty & Lemmas~\ref{lem:identities}, \ref{lem:gate}\\
Lemma~\ref{lem:dist} (subspace distance) & \ref{sec:repair} & rounding & --\\
Lemma~\ref{lem:repair} (rounding) & \ref{sec:repair} & rounding & Lemmas~\ref{lem:gate}, \ref{lem:dist}\\
Theorem~\ref{prop:valid} (linear rank inequalities) & \ref{sec:core} & bound, step 2 & Lemmas~\ref{lem:chain}, \ref{lem:encoding}, \ref{lem:dist}, \ref{lem:repair}\\
Lemma~\ref{lem:zero} (zero violation) & \ref{sec:proof-main} & bound & Theorem~\ref{prop:valid}\\
Lemma~\ref{lem:ratio} (proportional bound) & \ref{sec:proof-main} & bound & --\\
Theorem~\ref{thm:main} & \ref{sec:proof-main} & main result & Lemmas~\ref{lem:witness}, \ref{lem:encoding}, \ref{lem:zero}, \ref{lem:ratio}\\
Lemma~\ref{lem:core} (parity on conic combinations) & \ref{sec:nonattained} & Corollary~\ref{prop:nonattained} & Lemmas~\ref{lem:parity}, \ref{lem:encoding}\\
Corollary~\ref{prop:nonattained} (not closed) & \ref{sec:nonattained} & corollary & Lemmas~\ref{lem:witness}, \ref{lem:encoding}, \ref{lem:core}\\
Corollary~\ref{cor:boundary} (trade-off) & \ref{sec:proof-cor} & corollary & Lemmas~\ref{lem:witness}, \ref{lem:encoding}, Theorem~\ref{prop:valid}\\
Corollary~\ref{cor:semialg} (not semialgebraic) & \ref{sec:proof-cor} & corollary & Corollary~\ref{cor:boundary}\\
\bottomrule
\end{tabular}
\caption{Results proved in Sections~\ref{sec:matrix}--\ref{sec:proofs}, their roles in the argument, and the earlier results used directly in their proofs.}
\label{tab:deps}
\end{table}

\section{Eleven Subspaces}\label{app:eleven}

The encoding of Section~\ref{sec:circuit} gives each matrix graph and each copy of $\cS$ and $\cP$ its own subspace, and computes the products $\Sm\T$, $\T^2$ and $\T^2\Sm$ by gates. This appendix uses $11$ subspaces. It stores several matrices, or several copies of a subspace, in one subspace, and it replaces all gates but one by three auxiliary matrices whose errors are added to the violation. The penalty and the rounding are of the same kind as before, and Sections~\ref{sec:core} and~\ref{sec:proofs} apply.

\begin{theorem}\label{thm:eleven}
For every $N\ge11$ and every nonempty collection $\Phi$ of fields, $\cC_N(\Phi)$ is not polyhedral and not semialgebraic. For every $N\ge10$, $\cone\big(\bigcup_{\F\in\Phi}\cR_N(\F)\big)$ is not closed.
\end{theorem}

\subsection{Auxiliary matrices}

Let $(\F^D;\T,\Sm;\cS,\cP)$ be a configuration and let $\T_1,\T_2,\T_3$ be invertible $D\times D$ matrices, called \emph{auxiliary matrices}. The matrices $\T_1$ and $\T_3$ stand for $\T$, and $\T_2$ stands for $\T^2$. Four ranks count how far they are from these values and from the first condition of \eqref{eq:rel}:
\begin{align}
v_0=\rank(\T-\T_1),\quad v_1=\rank(\T_2-\T_1\T),\quad v_2=\rank(\T_2\Sm-\Sm\T_3),\quad v_3=\rank(\T_1-\T_3). \label{eq:aux}
\end{align}
If all four are $0$, then $\T_1=\T_3=\T$, $\T_2=\T^2$ and $\T^2\Sm=\Sm\T$. Let $v_{\cP}'=P-\dim\{\bx\in\cP:\T_2\bx\in\cP\}$, the term $v_{\cP}$ of \eqref{eq:V} with $\T_2$ in place of $\T^2$.

\begin{lemma}[Auxiliary matrices]\label{lem:aux}
For every configuration and all auxiliary matrices, the violation satisfies
\begin{align*}
v_{\times}+v_{\Sm}+v_{\cS}+v_{\cP}+v_{\cap}\le 3v_0+2v_1+v_2+v_3+v_{\Sm}+v_{\cS}+v_{\cP}'+v_{\cap},
\end{align*}
with equality when $\T_1=\T_3=\T$ and $\T_2=\T^2$.
\end{lemma}

\begin{proof}
The rank of a sum of matrices is at most the sum of their ranks. Since $\T_2-\T^2=(\T_2-\T_1\T)+(\T_1-\T)\T$, $\rank(\T_2-\T^2)\le v_1+v_0$. Since
\begin{align*}
\T^2\Sm-\Sm\T=(\T^2-\T_2)\Sm+(\T_2\Sm-\Sm\T_3)+\Sm(\T_3-\T_1)+\Sm(\T_1-\T),
\end{align*}
$v_{\times}\le(v_1+v_0)+v_2+v_3+v_0$. For a matrix $\A$, the number $P-\dim\{\bx\in\cP:\A\bx\in\cP\}$ is the rank of the map $\bx\mapsto\A\bx+\cP$ from $\cP$ to the quotient $\F^D/\cP$. The maps for $\A=\T^2$ and $\A=\T_2$ differ by the map for $\T^2-\T_2$, so $v_{\cP}\le v_{\cP}'+\rank(\T^2-\T_2)\le v_{\cP}'+v_1+v_0$. Adding the two bounds gives the inequality. If $\T_1=\T_3=\T$ and $\T_2=\T^2$, then $v_0=v_1=v_3=0$, $v_2=v_{\times}$ and $v_{\cP}'=v_{\cP}$.
\end{proof}

\subsection{The packed encoding}

This appendix uses four axes $\cE_0,\cE_1,\cE_2,\cE_3$, the four copies of $\F^D$ in $(\F^D)^4$, and $\cX^{(i)}$ again denotes the copy of a subspace $\cX\subseteq\F^D$ on axis $i$, as in Section~\ref{sec:graphs}. For invertible matrices $\A_0,\A_1,\A_2,\A_3$, the \emph{packed graph} is the subspace
\begin{align*}
\Omega(\A_0,\A_1,\A_2,\A_3)=\{(\A_0\bx,\A_1\bx,\A_2\bx,\A_3\bx):\bx\in\F^D\}
\end{align*}
of dimension $D$. For a subspace $\Omega$ and axes $i\ne j$, let $\Omega^{ij}$ be the sum of $\Omega$ and the two axes other than $i$ and $j$. For a packed graph, $\Omega^{ij}$ consists of the vectors $(\bx_0,\bx_1,\bx_2,\bx_3)$ with
\begin{align}
\bx_j=\A_j\A_i^{-1}\bx_i, \label{eq:pfree}
\end{align}
with the other two coordinates free. Thus a packed graph stores one matrix for each pair of axes, and $\Omega^{ij}$ keeps the matrix of the pair $i,j$ only.

Write $\cS^{\oplus}$ and $\cP^{\oplus}$ for the sums of the copies of $\cS$ and of $\cP$ on the four axes. The \emph{packed encoding} of a configuration $(\F^D;\T,\Sm;\cS,\cP)$ with auxiliary matrices $\T_1,\T_2,\T_3$ consists of $11$ subspaces of $(\F^D)^4$. Ten of them are inputs: the four axes, the two \emph{packed subspaces} $\cS^{\oplus},\cP^{\oplus}$, and the four packed graphs
\begin{align*}
\Omega_0=\Omega(\I,\I,\I,\I),\quad \Omega_1=\Omega(\T_2,\T,\I,\T),\quad \Omega_2=\Omega(\T_1,\I,\I,\T_1),\quad \Omega_3=\Omega(\Sm\T_3,\I,\Sm\T_3,\T_3).
\end{align*}
The eleventh subspace is the output of a gate with three parents, which extends Definition~\ref{def:encoding}:
\begin{align}
\Omega_4=\Omega_0^{13}\cap\Omega_3^{23}\cap\Omega_1^{02}=\Omega(\T_2\Sm,\I,\Sm,\I).\label{eq:pgates}
\end{align}
The equality holds by \eqref{eq:pfree}: the three parents require $\bx_1=\bx_3$, $\bx_2=\Sm\bx_3$ and $\bx_0=\T_2\bx_2$. Table~\ref{tab:pstore} lists the matrices that are used. The input $\Omega_3$ has two roles. It stores $\Sm$ from axis $3$ to axis $2$, which the gate uses, and it stores $\Sm\T_3$ from axis $1$ to axis $0$, which is compared with the matrix $\T_2\Sm$ of the gate output.

\begin{table}[H]
\centering
\small
\begin{tabular}{@{}lll@{}}
\toprule
subspace & axes & matrix\\
\midrule
$\Omega_1$ & $2\to1$,\ \ $2\to0$,\ \ $2\to3$,\ \ $1\to0$ & $\T$,\ \ $\T_2$,\ \ $\T$,\ \ $\T_2\T^{-1}$\\
$\Omega_2$ & $2\to3$,\ \ $1\to0$,\ \ $1\to3$ & $\T_1$,\ \ $\T_1$,\ \ $\T_1$\\
$\Omega_3$ & $3\to2$,\ \ $1\to0$,\ \ $1\to3$ & $\Sm$,\ \ $\Sm\T_3$,\ \ $\T_3$\\
$\Omega_4$ & $1\to0$ & $\T_2\Sm$\\
\bottomrule
\end{tabular}
\caption{The matrices of the packed graphs that the packed encoding uses, by \eqref{eq:pfree}.}
\label{tab:pstore}
\end{table}

From here on, $D,S,P,V$ and the terms of $V$ denote the following functions of the rank vector of an arbitrary arrangement of $11$ subspaces with the names above, and the violation of a configuration is always called by its name. Let $D=\dim\cE_0$, $S=\frac14\dim\cS^{\oplus}$, $P=\frac14\dim\cP^{\oplus}$ and
\begin{align*}
V=3v_0+2v_1+v_2+v_3+v_{\Sm}+v_{\cS}+v_{\cP}'+v_{\cap},
\end{align*}
where
\begin{equation*}\begin{aligned}
v_0&=\dim(\Omega_1+\Omega_2+\cE_0+\cE_1)-3\dim\cE_0, & v_{\Sm}&=\tfrac34\dim\cS^{\oplus}-\dim\big(\cS^{\oplus}\cap\Omega_3^{23}\big),\\
v_1&=\dim(\Omega_1+\Omega_2+\cE_2+\cE_3)-3\dim\cE_0, & v_{\cS}&=\tfrac14\dim\cS^{\oplus}-\tfrac14\dim\big(\cS^{\oplus}\cap\cP^{\oplus}\big),\\
v_2&=\dim(\Omega_3+\Omega_4+\cE_2+\cE_3)-3\dim\cE_0, & v_{\cP}'&=\tfrac34\dim\cP^{\oplus}-\dim\big(\cP^{\oplus}\cap\Omega_1^{02}\big),\\
v_3&=\dim(\Omega_2+\Omega_3+\cE_0+\cE_2)-3\dim\cE_0, & v_{\cap}&=\dim\big(\cP^{\oplus}\cap\Omega_1^{12}\big)-\tfrac12\dim\cP^{\oplus}.
\end{aligned}\end{equation*}
Each is a fixed linear combination of rank coordinates, since every intersection is an intersection of two sums of subspaces of the arrangement.

\begin{lemma}[Values on packed encodings]\label{lem:pvalues}
On the packed encoding of a configuration with auxiliary matrices, $D$, $S$ and $P$ equal the dimension of the space $\F^D$ of the configuration, the seed dimension and the parity dimension, $v_0,v_1,v_2,v_3$ equal the ranks \eqref{eq:aux}, and $v_{\Sm},v_{\cS},v_{\cP}',v_{\cap}$ equal the terms of Lemma~\ref{lem:aux}. Hence $V$ is at least the violation of the configuration, with equality when $\T_1=\T_3=\T$ and $\T_2=\T^2$.
\end{lemma}

\begin{proof}
The sums $\cS^{\oplus}$ and $\cP^{\oplus}$ are direct, so their dimensions are $4S$ and $4P$. Let $\Omega,\Omega'$ be packed graphs that store $\A$ and $\A'$ for the pair $i,j$. By \eqref{eq:pfree}, $\Omega^{ij}+\Omega'^{ij}$ consists of two free coordinates and the sum of the two sets of pairs $(\bx,\A\bx)$ and $(\bx,\A'\bx)$, so its dimension is $3D+\rank(\A-\A')$. By Table~\ref{tab:pstore}, this gives $v_0$ with the pair $2,3$, $v_2$ with the pair $0,1$ and $v_3$ with the pair $1,3$. For $v_1$, the pair $0,1$ gives $\rank(\T_2\T^{-1}-\T_1)=\rank(\T_2-\T_1\T)$. In each of the next three terms, the two free coordinates contribute two full copies of $\cS$ or $\cP$ to the intersection.
\begin{itemize}[itemsep=1pt]
\item $v_{\Sm}$: a vector with $\bx_2=\Sm\bx_3$ lies in $\cS^{\oplus}$ exactly when $\bx_3\in\cS$, $\Sm\bx_3\in\cS$ and $\bx_0,\bx_1\in\cS$, so the intersection has dimension $2S+\dim\{\bx\in\cS:\Sm\bx\in\cS\}$.
\item $v_{\cP}'$: in the same way, with $\bx_0=\T_2\bx_2$, the intersection has dimension $2P+\dim\{\bx\in\cP:\T_2\bx\in\cP\}$.
\item $v_{\cap}$: with $\bx_1=\T\bx_2$, the intersection has dimension $2P+\dim(\cP\cap\T\cP)$.
\end{itemize}
Finally, $\cS^{\oplus}\cap\cP^{\oplus}$ is the sum of the four copies of $\cS\cap\cP$, of dimension $4\dim(\cS\cap\cP)$. The last statement is Lemma~\ref{lem:aux}.
\end{proof}

\subsection{Penalty and rounding}

Below, $\Omega$ ranges over the four input packed graphs $\Omega_0,\ldots,\Omega_3$, and $\cU$ over the two packed subspaces $\cS^{\oplus},\cP^{\oplus}$. Let $\cE=\cE_0+\cE_1+\cE_2+\cE_3$, and for an axis $i$ let $\cE_{-i}$ be the sum of the other three axes. Let $\Delta_0$ be the sum of the following terms:
\begin{itemize}[itemsep=1pt]
\item \emph{Directness:} $\dim\cE_0+\dim\cE_1+\dim\cE_2+\dim\cE_3-\dim\cE$.
\item \emph{Containment:} $\dim(\cX+\cE)-\dim\cE$, for $\cX$ each $\Omega$ and each $\cU$.
\item \emph{Nullspace terms:} $\dim(\Omega\cap\cE_{-i})$, for each $\Omega$ and each axis $i$.
\item \emph{Image terms:} $\dim(\Omega+\cE)-\dim(\Omega+\cE_{-i})$, for each $\Omega$ and each axis $i$.
\item \emph{Equal coordinates:} $\dim(\Omega+\Omega_0^{ij})-\dim\Omega_0^{ij}$, for $\Omega=\Omega_1$ with the pair $1,3$, for $\Omega=\Omega_2$ with the pairs $1,2$ and $0,3$, and for $\Omega=\Omega_3$ with the pair $0,2$.
\item \emph{Gate terms:} for the gate output $\cZ=\Omega_4$ and each of its three parents $\cX$ in \eqref{eq:pgates}, $\dim(\cZ+\cX)-\dim\cX$, and in addition $\dim(\cZ+\cE)-\dim(\cZ+\cE_{-0})$.
\end{itemize}
Each term is nonnegative. When the axes are independent and $\cX\subseteq\cE$, let $\pi_i$ be the projection onto $\cE_i$ along $\cE_{-i}$. As in \eqref{eq:kercoker}, $\dim(\cX\cap\cE_{-i})$ is the dimension of the nullspace of $\pi_i$ on $\cX$, and $\dim(\cX+\cE)-\dim(\cX+\cE_{-i})=\dim\cE_i-\dim\pi_i(\cX)$. The equal-coordinates terms check the coordinates that are equal in the definitions of $\Omega_1,\Omega_2,\Omega_3$. The gate here has three parents, so the gate penalty \eqref{eq:gate} is replaced by two checks: the output lies in each parent, and its projection onto $\cE_0$ is all of $\cE_0$.

Two further terms check that a packed subspace is a sum of four copies of one subspace. For axes $\{i,j,k,k'\}=\{0,1,2,3\}$, let
\begin{align*}
\tau(\cU)&=\dim\cU-\sum_{i=0}^{3}\dim(\cU\cap\cE_i),\\
\xi_{ij}(\cU)&=\dim(\cU\cap\cE_i)+\dim(\cU\cap\cE_j)-2\big[\dim\big(\cU\cap\Omega_0^{ij}\big)-\dim(\cU\cap\cE_k)-\dim(\cU\cap\cE_{k'})\big].
\end{align*}
When $\Delta_0=0$, the term $\tau$ counts the dimensions of $\cU$ outside the sum of its parts on the axes, and $\xi_{ij}$ compares its parts on axes $i$ and $j$ through $\Omega_0$ (Lemma~\ref{lem:pframe}). When $\Delta_0>0$, both can be negative, and the multiple $\beta\Delta_0$ in the penalty $\Delta$ below compensates. Let
\begin{align*}
\Delta_{\oplus}=\sum_{\cU\in\{\cS^{\oplus},\cP^{\oplus}\}}\big[7\tau(\cU)+\xi_{01}(\cU)+\xi_{02}(\cU)+\xi_{03}(\cU)\big].
\end{align*}
For an absolute constant $\beta$ fixed in Lemma~\ref{lem:pround}, the penalty of an arrangement of $11$ subspaces is $\Delta=\beta\Delta_0+\Delta_{\oplus}$, a fixed linear combination of rank coordinates; it takes the place of the penalty of Section~\ref{sec:penalties}.

\begin{lemma}[Arrangements with $\Delta_0=0$]\label{lem:pframe}
Let $\Delta_0=0$. Then there are coordinates in which the axes are the coordinate axes of $(\F^D)^4$ and the five packed graphs $\Omega_0,\ldots,\Omega_4$ are those of a packed encoding, for invertible matrices $\T,\Sm,\T_1,\T_2,\T_3$. For each packed subspace $\cU$ there is a subspace $\cY\subseteq\F^D$ with
\begin{align*}
\dd\big(\cU,\cY^{(0)}+\cY^{(1)}+\cY^{(2)}+\cY^{(3)}\big)\le7\tau(\cU)+\xi_{01}(\cU)+\xi_{02}(\cU)+\xi_{03}(\cU).
\end{align*}
\end{lemma}

\begin{proof}
Every term of $\Delta_0$ is nonnegative, so each is $0$. The axes are independent, and each $\Omega$ and each $\cU$ lies in $\cE$. The four projections of each $\Omega$ have nullspace $\{\boldsymbol 0\}$ and image the whole axis, so the axes have the same dimension $D$, and $\Omega$ is the set of vectors $\bx+\boldsymbol\psi_1(\bx)+\boldsymbol\psi_2(\bx)+\boldsymbol\psi_3(\bx)$, $\bx\in\cE_0$, for invertible maps $\boldsymbol\psi_i:\cE_0\to\cE_i$. Identify $\cE_0$ with $\F^D$, and use the three maps of $\Omega_0$ to give the other axes coordinates in which $\Omega_0=\Omega(\I,\I,\I,\I)$. Then each of $\Omega_1,\Omega_2,\Omega_3$ is a packed graph $\Omega(\A_0,\A_1,\A_2,\A_3)$, whose four matrices are determined up to a common invertible factor on the right. The equal-coordinates terms give $\Omega\subseteq\Omega_0^{ij}$ for the listed pairs, i.e., $\A_1=\A_3$ for $\Omega_1$, $\A_1=\A_2$ and $\A_0=\A_3$ for $\Omega_2$, and $\A_0=\A_2$ for $\Omega_3$. Choose the common factor so that $\A_2=\I$ for $\Omega_1$ and $\A_1=\I$ for $\Omega_2$ and $\Omega_3$. Then $\Omega_1=\Omega(\T_2,\T,\I,\T)$, $\Omega_2=\Omega(\T_1,\I,\I,\T_1)$ and $\Omega_3=\Omega(\A,\I,\A,\T_3)$ for invertible matrices $\T,\T_1,\T_2,\T_3,\A$, and $\Omega_3$ has the form of a packed encoding with $\Sm=\A\T_3^{-1}$. The gate output $\cZ$ lies in the intersection of its three parents, which is the packed graph in \eqref{eq:pgates} and lies in $\cE$. The projection $\pi_0$ is invertible from this packed graph to $\cE_0$, and $\pi_0(\cZ)=\cE_0$ by the last gate term, so $\cZ$ is the whole packed graph.

Fix $\cU$. Let $\cY_i\subseteq\F^D$ be the subspace with $\cU\cap\cE_i=\cY_i^{(i)}$, and let $\cU'=\cY_0^{(0)}+\cY_1^{(1)}+\cY_2^{(2)}+\cY_3^{(3)}\subseteq\cU$. This sum is direct, so $\tau(\cU)=\dim\cU-\dim\cU'=\dd(\cU,\cU')\ge0$. A vector of $\Omega_0^{ij}$ has $\bx_i=\bx_j$, and it lies in $\cU'$ exactly when $\bx_i\in\cY_i\cap\cY_j$, $\bx_k\in\cY_k$ and $\bx_{k'}\in\cY_{k'}$, so
\begin{align*}
\xi_{ij}(\cU')=\dim\cY_i+\dim\cY_j-2\dim(\cY_i\cap\cY_j)=\dd(\cY_i,\cY_j).
\end{align*}
The subspaces $\cU$ and $\cU'$ have the same intersections with the axes, and by \eqref{eq:shrink}, $\cU\cap\Omega_0^{ij}$ has at most $\tau(\cU)$ more dimensions than $\cU'\cap\Omega_0^{ij}$. Hence $\xi_{ij}(\cU')\le\xi_{ij}(\cU)+2\tau(\cU)$, and
\begin{align*}
7\tau(\cU)+\xi_{01}(\cU)+\xi_{02}(\cU)+\xi_{03}(\cU)\ge\tau(\cU)+\dd(\cY_0,\cY_1)+\dd(\cY_0,\cY_2)+\dd(\cY_0,\cY_3).
\end{align*}
Let $\cY=\cY_0$. The right side is $\dd(\cU,\cU')+\dd\big(\cU',\cY^{(0)}+\cY^{(1)}+\cY^{(2)}+\cY^{(3)}\big)$, since the axes are independent, and the triangle inequality of Lemma~\ref{lem:dist} gives the claim.
\end{proof}

\begin{lemma}[Penalty and rounding for $11$ subspaces]\label{lem:pround}
There is an absolute constant $\beta$ such that, for every arrangement of $11$ subspaces:
\begin{enumerate}[label=(\alph*),itemsep=1pt]
\item $\Delta\ge0$;
\item $\Delta=0$ if and only if the arrangement is, in some coordinates, the packed encoding of a configuration with auxiliary matrices;
\item the arrangement can be changed to one with $\Delta=0$ by moving each subspace by distance at most an absolute constant times $\Delta$.
\end{enumerate}
\end{lemma}

\begin{proof}
We follow the proof of Lemma~\ref{lem:repair}. We write $O(\Delta_0)$ for a quantity whose absolute value is at most an absolute constant times $\Delta_0$, the value for the original arrangement. As there, each term of $\Delta_0$ is a combination of boundedly many rank coordinates, so if every subspace has moved by $O(\Delta_0)$, each term has changed by $O(\Delta_0)$ and is still $O(\Delta_0)$. The gate output is left unchanged until Step~4.

\emph{Step 1: Independent axes of equal dimension.} Keep $\cE_0$ and, for $i=1,2,3$ in this order, replace $\cE_i$ by a complement of $\cE_i\cap(\cE_0+\cdots+\cE_{i-1})$ in $\cE_i$. The three replacements preserve $\cE_0+\cE_1+\cE_2+\cE_3$ and make the sum direct. Together they remove exactly the directness term, at most $\Delta_0$ dimensions. Replace each $\Omega$ and each $\cU$ by its intersection with the new $\cE$. Each moves by at most $2\Delta_0$: its containment term pays for intersecting with the original $\cE$, and \eqref{eq:shrink} for the dimensions removed from the axes. Now the nullspace term is the dimension of the nullspace of $\pi_i$ on $\Omega$ and the image term is $\dim\cE_i-\dim\pi_i(\Omega)$, so $\dim\cE_i=\dim\Omega+O(\Delta_0)$ for every axis $i$. Applied to $\Omega_0$, this shows that the four axes have dimensions within $O(\Delta_0)$ of each other. Shrink each axis to a subspace of the smallest dimension $D'$, removing $O(\Delta_0)$ dimensions, and intersect each $\Omega$ and each $\cU$ again with $\cE$, which moves it by $O(\Delta_0)$ by \eqref{eq:shrink}.

\emph{Step 2: Complete $\Omega_0$.} The four nullspaces $\Omega_0\cap\cE_{-i}$ have $O(\Delta_0)$ dimensions each. Replace $\Omega_0$ by a complement of their sum in $\Omega_0$. All four projections of the new $\Omega_0$ have nullspace $\{\boldsymbol 0\}$, so it is the set of vectors $\bx+\boldsymbol\psi_1(\bx)+\boldsymbol\psi_2(\bx)+\boldsymbol\psi_3(\bx)$, $\bx\in\cE_0'$, for a subspace $\cE_0'\subseteq\cE_0$ and invertible maps $\boldsymbol\psi_i$ from $\cE_0'$ to a subspace of $\cE_i$. Each of the four subspaces misses $O(\Delta_0)$ dimensions of its axis, and the axes have the same dimension, so the four complements have equal dimension. Extend each $\boldsymbol\psi_i$ by an invertible map between the complements, and replace $\Omega_0$ by the set of these vectors with $\bx\in\cE_0$. The two replacements delete and add $O(\Delta_0)$ dimensions. As in the proof of Lemma~\ref{lem:pframe}, choose coordinates in which $\Omega_0=\Omega(\I,\I,\I,\I)$.

\emph{Step 3: Complete $\Omega_1,\Omega_2,\Omega_3$.} Let $\Omega$ be one of them. Replace $\Omega$ by its intersection with the subspaces $\Omega_0^{ij}$ of its equal-coordinates terms, which removes at most the sum of these terms, $O(\Delta_0)$ dimensions. Then, as in Step~2, replace $\Omega$ by a complement of the sum of its four nullspaces. Now $\Omega$ is the set of vectors $(\bx,\boldsymbol\psi_1\bx,\boldsymbol\psi_2\bx,\boldsymbol\psi_3\bx)$, $\bx\in\cE_0'$, where now $\cE_0'$ is the projection of $\Omega$ onto $\cE_0=\F^{D'}$, which misses $O(\Delta_0)$ dimensions, and each $\boldsymbol\psi_i$ is an invertible map between $\cE_0'$ and a subspace of $\F^{D'}$. By the first replacement, the maps on equal coordinates are the same map, and a map on a coordinate equal to coordinate $0$ is the identity. Extend the identity by the identity. Extend each of the other distinct maps to an invertible map of $\F^{D'}$, by an invertible map between a complement of $\cE_0'$ and a complement of its image. Then replace $\Omega$ by the set of these vectors with $\bx\in\F^{D'}$. This adds $O(\Delta_0)$ dimensions. Now the three graphs have the form of a packed encoding, every input has moved by $O(\Delta_0)$, and every term of $\Delta_0$ other than the gate terms is $0$.

\emph{Step 4: Recompute the gate.} Let $\cZ=\Omega_4$, with parents $\cX_1,\cX_2,\cX_3$, and let $\cX_1^\ast,\cX_2^\ast,\cX_3^\ast$ be the parents formed from the rounded inputs. Let $\cX$ be one of the parents and $\cX^\ast$ the corresponding rounded parent. Since $\cX$ is a sum of three inputs, $\dd(\cX,\cX^\ast)=O(\Delta_0)$ by Lemma~\ref{lem:dist}. The codimension of $\cZ\cap\cX^\ast$ in $\cZ$, $\dim\cZ-\dim(\cZ\cap\cX^\ast)$, is at most the gate term $\dim(\cZ+\cX)-\dim\cX$ plus $\dd(\cX,\cX^\ast)$, by Lemma~\ref{lem:dist}. So replacing $\cZ$ by $\cZ\cap\cX_1^\ast\cap\cX_2^\ast\cap\cX_3^\ast$ removes $O(\Delta_0)$ dimensions, as in the proof of Lemma~\ref{lem:gate}. The new $\cZ$ lies in $\cX_1^\ast\cap\cX_2^\ast\cap\cX_3^\ast$, which is the packed graph of \eqref{eq:pgates} for the rounded inputs. The projection $\pi_0$ is invertible from this packed graph to $\cE_0$, so the packed graph has $D'-\dim\pi_0(\cZ)$ more dimensions than $\cZ$. Since the new $\cZ$ lies in $\cE$, this number is the last gate term of the current arrangement, which is $O(\Delta_0)$. Replace $\cZ$ by the packed graph. After this step $\Delta_0=0$, and every subspace has moved by $O(\Delta_0)$.

\emph{Step 5: Packed subspaces.} Write $\Delta_{\oplus}^\ast$ for the value of $\Delta_{\oplus}$ after Step~4. The function $\Delta_{\oplus}$ is a fixed linear combination of rank coordinates and every subspace has moved by $O(\Delta_0)$, so by Lemma~\ref{lem:dist} there is an absolute constant $\beta_1$ with $\Delta_{\oplus}^\ast\le\Delta_{\oplus}+\beta_1\Delta_0$. Let $\beta=\beta_1+1$. By Lemma~\ref{lem:pframe}, applied after Step~4, each of the two terms of $\Delta_{\oplus}^\ast$ is nonnegative, and each $\cU$ can be moved to a sum of four copies of one subspace by a distance of at most its term. Hence
\begin{align*}
\Delta=\beta\Delta_0+\Delta_{\oplus}\ge\Delta_0+\Delta_{\oplus}^\ast\ge0,
\end{align*}
which is (a), and every subspace has moved by $O(\Delta_0)+\Delta_{\oplus}^\ast$, at most an absolute constant times $\Delta$. The new packed subspaces lie in $\cE$, so $\Delta_0$ is still $0$. By Lemma~\ref{lem:pframe}, the final arrangement is the packed encoding of a configuration $(\F^{D'};\T,\Sm;\cS,\cP)$ with auxiliary matrices, where $\cS$ and $\cP$ are the subspaces whose copies form the two packed subspaces. On a packed encoding, every term of $\Delta_0$ is $0$ by \eqref{eq:pfree} and \eqref{eq:pgates}, and $\tau=\xi_{01}=\xi_{02}=\xi_{03}=0$ by the computation in the proof of Lemma~\ref{lem:pframe}, so $\Delta=0$. This proves (c) and one direction of (b). Conversely, if $\Delta=0$, the display gives $\Delta_0=0$ and $\Delta_{\oplus}^\ast=0$. Steps~1--4 move each subspace by $O(\Delta_0)=0$, and Step~5 moves each $\cU$ by at most its term of $\Delta_{\oplus}^\ast$, which is nonnegative and hence $0$. So no subspace moves and the arrangement is itself a packed encoding.
\end{proof}

\subsection{Proof of Theorem~\ref{thm:eleven}}

Sections~\ref{sec:core} and~\ref{sec:proofs} use the encoding only through Lemma~\ref{lem:encoding} and Lemma~\ref{lem:repair}. For $11$ subspaces, Lemma~\ref{lem:pround} replaces Lemma~\ref{lem:encoding}(b),(c) and Lemma~\ref{lem:repair}, and Lemma~\ref{lem:pvalues} replaces Lemma~\ref{lem:encoding}(a) in the following form. At a rank vector with $\Delta=0$, $D,S,P$ are those of a configuration and $V$ is at least its violation. Hence $V\ge0$, \eqref{eq:exactineq} holds by Lemma~\ref{lem:chain}, and $V=0$ implies that the violation is $0$. For the cycle configurations and for $(\F^1;\I,\I;\{\boldsymbol 0\},\{\boldsymbol 0\})$, take $\T_1=\T_3=\T$ and $\T_2=\T^2$, so that $V$ equals the violation. Replace $20$ by $11$ throughout, including the reduction from larger $N$ at the start of Section~\ref{sec:proofs}, use the penalty $\Delta$ of this appendix, and replace the constant in \eqref{eq:fmove} by another absolute constant. Then the proof of Theorem~\ref{prop:valid} gives \eqref{eq:valid} on $\cC_{11}(\Phi)$, and the proofs of Theorem~\ref{thm:main} and of Corollaries~\ref{cor:boundary} and~\ref{cor:semialg} apply. This proves the first statement for every $N\ge11$.

For the conic hull, the seed is not needed. Omit $\cS^{\oplus}$, which leaves $10$ subspaces, and let $V=3v_0+2v_1+v_2+v_3+v_{\cP}'+v_{\cap}$, with $\Delta$ without the terms of $\cS^{\oplus}$. Lemmas~\ref{lem:pvalues}--\ref{lem:pround} hold with the same proofs for configurations with $\cS=\{\boldsymbol 0\}$. Lemma~\ref{lem:parity} holds for every configuration, so Lemma~\ref{lem:core} and the proof of Corollary~\ref{prop:nonattained} apply to the cycle configurations with the seed replaced by $\{\boldsymbol 0\}$, which have violation $1$ and $P=(D-1)/2$. In that proof, every rank coordinate is now at most $4D$, the dimension of the four axes together. This proves the second statement for every $N\ge10$.

\end{document}